\documentclass{article}
\usepackage{arxiv}
\usepackage[utf8]{inputenc}
\usepackage[T1]{fontenc}
\usepackage{microtype}
\usepackage{cite}
\usepackage{amsmath,amssymb,amsfonts}
\usepackage{graphicx}
\usepackage{booktabs}
\usepackage{multirow}
\usepackage{placeins}
\usepackage{float}
\usepackage{array}
\usepackage{textcomp}
\usepackage{xurl}
\usepackage[hidelinks]{hyperref}

\makeatletter
\def\bstctlcite#1{\@bsphack
  \@for\@citeb:=#1\do{%
    \edef\@citeb{\expandafter\@firstofone\@citeb}%
    \if@filesw\immediate\write\@auxout{\string\citation{\@citeb}}\fi}%
  \@esphack}
\makeatother

\newcommand{\modeldiff}{\Delta_{\mathrm{model-spherical}}}
\newcommand{\traindiff}{\Delta_{\mathrm{channel-sample}}}
\newcommand{\rowstack}[1]{\ensuremath{\vcenter{\hbox{\shortstack{#1}}}}}
\newcolumntype{L}[1]{>{\raggedright\arraybackslash}p{#1}}
\AddToHook{env/table/begin}{\setlength{\abovecaptionskip}{0pt}\setlength{\belowcaptionskip}{7pt}\footnotesize}

\renewcommand{\shorttitle}{Evaluating Missing-Channel EEG Recovery by Prediction Preservation in BCIs}
\date{}

\hypersetup{
  pdftitle={Beyond Reconstruction Error: Evaluating Missing-Channel EEG Recovery by Prediction Preservation in Brain-Computer Interfaces},
  pdfsubject={eess.SP, cs.LG, q-bio.NC},
  pdfauthor={Jiwoon Lee, Youngshin Kang, Junghwan Lee, Syed Bahauddin Alam, Cheolsoo Park},
  pdfkeywords={Brain-computer interfaces, Covariance matrices, Electroencephalography, Missing data, Time-series imputation}
}

\title{Beyond Reconstruction Error: Evaluating Missing-Channel EEG Recovery by Prediction Preservation in Brain--Computer Interfaces}

\author{%
  Jiwoon Lee$^{1,2}$ \And
  Youngshin Kang$^{2}$ \And
  Junghwan Lee$^{2}$ \AND
  Syed Bahauddin Alam$^{1,3,*}$ \And
  Cheolsoo Park$^{2,*}$ \AND
  \normalfont\small $^{1}$Department of Nuclear, Plasma, and Radiological Engineering (NPRE),\\
  \normalfont\small University of Illinois Urbana-Champaign, Urbana, IL 61801, USA\\
  \normalfont\small $^{2}$Department of Computer Engineering, Kwangwoon University, Seoul 01897, South Korea\\
  \normalfont\small $^{3}$National Center for Supercomputing Applications (NCSA),\\
  \normalfont\small University of Illinois Urbana-Champaign, Urbana, IL 61801, USA\\[4pt]
  \normalfont\small $^{*}$Co-corresponding authors: \texttt{parkcheolsoo@kw.ac.kr},\enspace \texttt{alams@illinois.edu}
}

\begin{document}
\bstctlcite{IEEEcontrol}
\maketitle

% IEEE PSPB Operations Manual 8.1.9 preprint notice (required once submitted to IEEE; comment out if posting prior to IEEE submission):
\begingroup
\renewcommand\thefootnote{}%
\footnote{This work has been submitted to the IEEE for possible publication. Copyright may be transferred without notice, after which this version may no longer be accessible.}%
\addtocounter{footnote}{-1}%
\endgroup

\begin{abstract}
When electrodes fail after a brain--computer interface (BCI) has been calibrated, the missing electroencephalography (EEG) channels are usually reconstructed so that the decoder can continue to operate, and the reconstruction method is typically chosen by signal error. Whether this choice preserves the decoder's predictions is unclear. We compared spherical-spline interpolation, three models trained for this study (two generative models and the self-attention model SAITS) and the pretrained ZUNA~1.1 model in nine BCI Competition IV Dataset 2a participants and 30 PhysioNet participants, at two channel-loss levels per dataset, with participant-specific Riemannian tangent-space classifiers held fixed. The ranking of methods depended on the criterion. SAITS achieved the lowest missing-channel mean absolute error (MAE) and spherical splines the lowest Frobenius covariance error, whereas all three study-trained models had lower log-Euclidean and affine-invariant Riemannian errors than splines in the BCI dataset. In participants excluded from model fitting and method selection, choosing the method by MAE rather than by prediction-change rate (the disagreement between predictions for reconstructed and fully observed signals) increased prediction changes by 7.9 and 7.0 percentage points with three and six missing BCI channels and by 7.4 points with eight missing PhysioNet channels, but decreased them by 6.9 points with 16. No criterion therefore transferred consistently to held-out participants. Reconstruction methods for covariance-based BCIs should be validated in held-out participants at the intended downstream endpoint, with prediction preservation reported separately from decoding accuracy.
\end{abstract}


\section{Introduction}
\label{sec:introduction}
Missing electroencephalography (EEG) channels arise from poor electrode contact, amplifier failure, motion, and channel rejection~\cite{bigdely2015,jas2017}. Reconstructing these channels can preserve a fixed sensor layout for visualization, brain--computer interface (BCI) decoding, connectivity estimation, and covariance-based analysis. Spherical-spline interpolation remains a standard method because it uses electrode coordinates without learning a signal prior~\cite{perrin1989,ferree2006,gramfort2013}. Reference-aware and source-model methods impose different spatial assumptions~\cite{dong2021,cai2025}.

Learned EEG reconstruction now includes autoregressive and spatiotemporal models~\cite{kanemura2018,bahador2021}, convolutional upsampling and spatial super-resolution~\cite{svantesson2021,kwon2019,tang2023}, attention-based interpolation~\cite{liu2023}, and generative sequence imputation~\cite{lee2021}. Recent diffusion and neural-field methods explicitly target missing-channel reconstruction, transfer across electrode layouts, or unseen-electrode generation~\cite{warner2026zuna,warner2026zuna11,kang2026,yao2026topodiff,liu2026srgdiff,liu2026scalpinr}. Topology-guided state-space diffusion (TGSD), TopoDiff, and step-aware residual-guided diffusion (SRGDiff) report both signal reconstruction and downstream classification~\cite{kang2026,yao2026topodiff,liu2026srgdiff}.

Waveform error measures how closely a reconstruction matches the recorded signal. Studies of diffusion-based electrocardiogram imputation, for example, report mean absolute error (MAE) and root mean squared error (RMSE)~\cite{lee2022ecgdiffusion,lopezalcaraz2023sssd}. In electrocorticography, Vetter et al. compared imputed and recorded channels using channel-wise correlations and power spectra, then measured how accurately a classifier distinguished movement from rest after imputation~\cite{vetter2024neurodiffusion}. Beyond imputation, learned EEG decomposition has also been evaluated in terms of task-relevant oscillatory components and motor-imagery classification performance~\cite{yu2024deepemd}. In EEG-based BCIs, Riemannian classifiers derive their features from spatial covariance matrices~\cite{barachant2012,yger2017,congedo2017}. When channels fail after participant-specific calibration, reconstruction retains the classifier's sensor layout, but a small signal error need not preserve its predictions. Here, prediction preservation means agreement between a fixed classifier's predictions for reconstructed and fully observed signals. It is distinct from decoding accuracy: a changed prediction can either introduce an error or correct an existing one.

Three methodological choices can affect this comparison. First, temporal interpolation addresses intermittently missing samples, whereas spherical-spline interpolation addresses complete spatial-channel loss. Second, sample-wise training masks and complete-channel testing represent different missingness distributions. Third, Frobenius, log-Euclidean, and affine-invariant Riemannian distances quantify different changes in a covariance matrix~\cite{moakher2005,arsigny2007}. Shrinkage, which regularizes sample covariance toward a scaled identity matrix, can stabilize covariance estimation~\cite{ledoit2004,chen2010}, but the estimator and distance must both be specified when comparing reconstruction methods. EEG multiverse analyses and cross-participant BCI studies similarly show that processing choices and population shifts change empirical conclusions~\cite{clayson2021,delorme2023,lotte2018,varoquaux2017,zanini2018,he2020}.

It remains unclear whether the criterion used to choose a reconstruction method matters for the decoder in participants excluded from that choice. We therefore investigated three questions: whether signal error, covariance error, and prediction-change rate select the same reconstruction method; whether reconstruction-method rankings depend on the choice of covariance distance; and how methods selected by each criterion differ in prediction preservation among participants excluded from method selection. We compared spherical-spline interpolation, three study-trained models and pretrained ZUNA~1.1 on BCI Competition IV Dataset 2a and PhysioNet, at two channel-loss levels per dataset. In the held-out analyses, evaluation participants were excluded from study-trained reconstruction-model fitting and from method selection, whereas their classifiers remained participant-specific and fixed.

The study makes three contributions. First, it shows that method ranking is criterion-dependent: signal error, Frobenius covariance error and prediction-change rate selected different methods, and the covariance ordering changed with the distance. Second, it evaluates the selection rule itself, rather than only the selected method, by testing each criterion's choice in held-out participants. Third, it separates prediction preservation from decoding accuracy by reporting prediction-change rate, correct-prediction loss and balanced accuracy for the same fixed classifiers. Exploratory diagnostics describe selection margins and participant heterogeneity without assigning a cause to the observed instability.

\section{Materials and Methods}
\label{sec:methods}

\subsection{Study Design}
\label{sec:design}

\begin{figure}[!htbp]
\centering
\includegraphics[width=\textwidth]{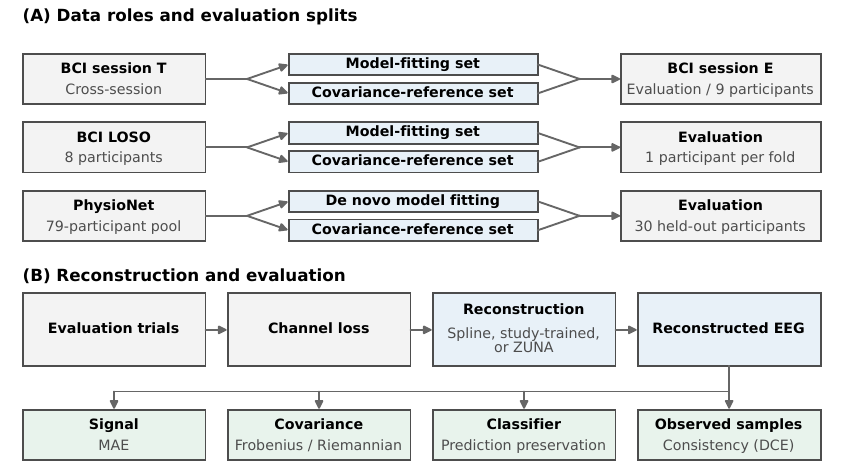}
\caption{Experimental design. (A) Reconstruction-model fitting, covariance-reference estimation, and evaluation partitions. The cross-session BCI analysis separated trials by session. BCI LOSO additionally excluded the evaluation participant from fitting and reference estimation; PhysioNet used 30 evaluation participants outside the 79-participant training pool. The covariance reference supported the auxiliary recovery-proxy analysis, not classifier calibration. (B) Channel removal, reconstruction, and comparison with fully observed targets. Three or six of 22 BCI channels and eight or 16 of 64 PhysioNet channels were removed. Participant-specific classifier calibration and held-out method selection are described in Section~\ref{sec:downstream}. DCE: data-consistency error; MAE: mean absolute error.}
\label{fig:framework}
\end{figure}

We kept evaluation trials separate from reconstruction-model fitting and covariance-reference estimation so that they could influence neither the fitted model nor the covariance reference (Fig.~\ref{fig:framework} and Table~\ref{tab:datasets}). Only the auxiliary recovery-proxy analysis used the covariance reference. Each classifier had its own participant-specific calibration.

The three study-trained models were a denoising diffusion probabilistic model with hard data consistency (DDPM-HDC), masked conditional flow matching with hard data consistency (MCFM-HDC), and Self-Attention-based Imputation for Time Series (SAITS). Cross-session BCI experiments used sample-wise and complete-channel training masks, each with three random seeds. Leave-one-subject-out (LOSO) analysis retrained the models in nine participant-held-out folds; PhysioNet models were trained from scratch on a separate 79-participant pool. ZUNA 1.1 was evaluated without fine-tuning, using three BCI inference seeds and one PhysioNet inference seed. A BCI sensitivity analysis changed only montage scaling. Downstream classification was specified after the reconstruction comparison but before reconstructed-trial scoring and is reported as a secondary analysis.

\subsection{BCI Competition IV 2a}
\label{sec:bci}

BCI Competition IV Dataset 2a contains two sessions from nine participants performing left-hand, right-hand, both-feet, and tongue motor imagery~\cite{brunner2008,tangermann2012}. We read the General Data Format (GDF) recordings with MNE-Python, retained 22 EEG channels, and applied a zero-phase finite-impulse-response (FIR) filter with a 1--40-Hz passband. Signals retained the dataset-provided left-mastoid reference; no additional notch filtering was applied. Event 768 defined trial onset. Four-second epochs spanning 2--6 s after trial onset covered cue presentation and the motor-imagery interval with the original 250-Hz sampling rate retained. In all 18 GDF files, the cue marker occurred 2.0 s after Event 768. Signals were converted to microvolts and temporally demeaned within each channel and trial. The training session (Session T) supplied 1,512 model-fitting trials and 432 nonoverlapping covariance-reference trials. The remaining 648 trials were reserved for the planned filter-bank common spatial pattern with linear discriminant analysis (FBCSP-LDA) evaluation. All 2,592 trials from the evaluation session (Session E) were used in the cross-session reconstruction analysis. Trials marked by Event 1023 were retained in the primary analysis and examined separately in artifact-stratified sensitivity analyses.

In each LOSO fold, all trials from one participant were excluded from reconstruction-model fitting and covariance-reference estimation, and that participant's 288 Session-E trials were evaluated. Three models, three seeds, and nine held-out participants yielded $3\times3\times9=81$ model-training runs. This analysis evaluated reconstruction in a participant excluded from training but recorded under the same acquisition protocol.

\subsection{PhysioNet Participant Holdout}
\label{sec:physionet}

The PhysioNet EEG Motor Movement/Imagery Dataset, version 1.0.0, contains recordings from 109 participants acquired with BCI2000~\cite{schalk2009eegmmidb,schalk2004,pollard2026}. We used runs 4, 8, and 12 for left-fist versus right-fist motor imagery, retained 64 EEG channels, and applied the same 1--40-Hz zero-phase FIR filter and dataset-provided reference. No notch filter was applied. Signals were resampled to 128 Hz, divided into 0--4-s epochs, converted to microvolts, and temporally demeaned within each channel and trial. Seventy-nine participants formed the training pool, and 30 were excluded from study-trained reconstruction-model fitting and covariance-reference estimation. Deterministic stratified sampling across participants, runs, and classes selected 1,512 model-fitting trials and 512 reference trials from the training pool. The fitting-set size matched that used for BCI; the remaining training-pool trials were not used for model fitting. Reconstruction evaluation used 1,341 trials from the 30 held-out participants, whereas downstream evaluation used only their 447 trials from run 12. Participant assignments and trial-selection details accompany the source data. DDPM-HDC, MCFM-HDC, and SAITS were trained from scratch with three seeds, independently of the BCI weights.

We conducted a secondary analysis of these publicly available EEG datasets~\cite{brunner2008,tangermann2012,schalk2009eegmmidb} without participant contact or new data collection.

\begin{table}[!htbp]
\caption{Datasets, Training Partitions, and Evaluation Sets}
\label{tab:datasets}
\centering
\footnotesize
\setlength{\tabcolsep}{3.5pt}
\begin{tabular*}{\textwidth}{@{\extracolsep{\fill}}lcccccc@{}}
\toprule
Dataset/analysis & Channels & Participants & \shortstack{Model-fit\\trials} & \shortstack{Reference\\trials} & \shortstack{Evaluation\\trials} & \shortstack{Missing\\channels} \\
\midrule
BCI cross-session & 22 & 9 & 1,512 & 432 & 2,592 & 3 or 6 \\
\addlinespace[1.8pt]
BCI LOSO & 22 & 9 folds & \rowstack{Participant\\excluded} & \rowstack{Participant\\excluded} & 288/fold & 3 or 6 \\
\addlinespace[1.8pt]
PhysioNet holdout & 64 & \rowstack{79 training\\30 held out} & 1,512 & 512 & 1,341 & 8 or 16 \\
\bottomrule
\end{tabular*}
\par\vspace{6pt}
\noindent\parbox{\textwidth}{\footnotesize Evaluation counts refer to reconstruction. Downstream evaluation used all 2,592 BCI Session-E trials and 447 PhysioNet run-12 trials. Classifiers were calibrated separately for each evaluation participant on fully observed Session T (BCI) or runs 4 and 8 (PhysioNet).}
\end{table}

\subsection{Missing-Channel Simulation and Interpolation Baseline}
\label{sec:masks}

For each target trial, a deterministic trial-indexed mask removed all time samples from a channel subset drawn uniformly without replacement: three or six BCI channels, or eight or 16 PhysioNet channels. For a given trial and missing-channel level, every reconstruction method and seed received exactly the same missing-channel subset. This pairing ensured that method comparisons used the same missing observations, although the subset could change between trials. Table~\ref{tab:s7} reports mask diversity and per-channel exposure. A separate sensitivity analysis kept one subset missing throughout a participant's Session-E recording and repeated this procedure with three deterministic subsets per participant and missing-channel level.

Spherical-spline interpolation used standard montage coordinates and MNE-Python regularization $\alpha=10^{-5}$~\cite{perrin1989,ferree2006,petrichella2016,gramfort2013}. Observed samples were copied back into every reconstruction before evaluation. Temporal linear and cubic interpolation and piecewise cubic Hermite interpolating polynomial (PCHIP) interpolation were used only for sample-wise or temporal-block missingness (Fig.~\ref{fig:s3}), not for complete-channel loss.

\subsection{Study-Trained Models and Pretrained ZUNA}
\label{sec:models}

DDPM-HDC was based on denoising diffusion and conditional diffusion imputation~\cite{ho2020,tashiro2021}, MCFM-HDC on conditional flow matching~\cite{lipman2023}, and SAITS on deterministic self-attention imputation~\cite{du2023}. In the cross-session BCI analysis, each model was trained separately with sample-wise masks and complete-channel masks. Complete-channel training sampled either three or six BCI channels per trial; PhysioNet sampled eight or 16. The BCI LOSO analysis and the PhysioNet participant-holdout analysis used only complete-channel training. Appendix~\ref{app:methods} specifies the mask probabilities and resampling procedure. Each model estimated channel-wise means and standard deviations using only its model-fitting trials. These statistics normalized the evaluation input, and reconstructed outputs were transformed back to microvolts before metric calculation. In LOSO, normalization statistics therefore also excluded the evaluation participant.

The three models used Adam, 60 epochs, and three training seeds. DDPM-HDC and MCFM-HDC shared a temporal-convolution backbone and optimized missing-region noise and velocity losses, respectively; SAITS used self-attention imputation. Normalization, architecture, optimizer settings, parameter counts, and sampling schedules are specified in Appendix~\ref{sup:training}. Every fit used its final-epoch checkpoint. Hyperparameters and checkpoint choices were fixed independently of evaluation outcomes; retained histories describe training loss (Fig.~\ref{fig:s5} and Table~\ref{tab:s4}).

ZUNA~1.1 is a pretrained 380-million-parameter diffusion autoencoder~\cite{warner2026zuna11}, evaluated with frozen weights, 50 sampling steps, three BCI inference seeds, and one PhysioNet seed. After an audit revealed hidden-target dependence in our initial pipeline's preprocessing and inverse scaling, we fixed an observed-only adaptation before corrected scoring and recomputed all ZUNA results. Hidden samples were zeroed before native filtering and resampling, reference and normalization statistics used only observed channels, missing channels received zero normalized input and mean with median observed-channel inverse scaling, and observed samples were restored exactly. Fixed-seed counterfactual tests changing hidden values produced identical preprocessing statistics and GPU outputs across all four dataset--severity conditions (Appendix~\ref{app:methods}).

Nine of 22 BCI channels and nine of 64 PhysioNet channels exceeded the configured $\pm0.12$-m coordinate range; warning-and-clamp behavior was retained. A BCI sensitivity isotropically scaled the montage by approximately 0.848 while preserving signals, masks, weights, and sampling. Available corpus records left BCI IV 2a membership in ZUNA pretraining unresolved. The original ZUNA report evaluated the same 109-participant BCI2000 corpus used here as PhysioNet~\cite{warner2026zuna}. Thus, PhysioNet provides a participant holdout for the study-trained models, but is not a dataset previously unseen in ZUNA's published evaluation.

Let $m$ be a binary mask with value 1 at observed samples and 0 at missing samples, and let $c$ be the corrupted input. For each method, $g$ denotes its reconstruction before the observed samples are restored. The final reconstructed signal is
\begin{equation}
r=m\odot c+(1-m)\odot g,
\label{eq:projection}
\end{equation}
where $\odot$ denotes elementwise multiplication. Thus, $r$ retains the original observed samples and uses $g$ only at missing samples. The data-consistency error (DCE) checks preservation of observed samples; MAE and RMSE assess recovery of missing samples.

\subsection{Signal-Reconstruction and Covariance Metrics}
\label{sec:metrics}

For each trial, let $x$ denote the fully observed target and $r$ the final reconstruction. Missing-region MAE and RMSE were calculated only over channel--time samples marked as missing:
\begin{align}
\mathrm{MAE}_{\mathrm{miss}}&=\frac{\sum (1-m)|r-x|}{\sum(1-m)+\epsilon},\label{eq:mae}\\
\mathrm{RMSE}_{\mathrm{miss}}&=\left\{\frac{\sum(1-m)(r-x)^2}{\sum(1-m)+\epsilon}\right\}^{1/2},\label{eq:rmse}
\end{align}
where the sums run over channels and time samples and $\epsilon=10^{-12}$. DCE was the sum of absolute reconstruction differences at observed samples divided by the summed absolute observed-signal amplitude, with the same stabilizer in the denominator.

We estimated a spatial covariance matrix separately for each target trial and its reconstruction, then divided each matrix by its trace. Oracle approximating shrinkage (OAS) was the primary covariance estimator~\cite{chen2010}; Ledoit--Wolf shrinkage was used in a sensitivity analysis~\cite{ledoit2004}. These estimators regularize the sample covariance toward a scaled identity matrix. Let $\widehat{\Sigma}(r)$ and $\widehat{\Sigma}(x)$ denote the estimated covariance matrices. Their reconstruction error under matrix distance $d$ was
\begin{equation}
E_d(r,x)=d\!\left(\frac{\widehat{\Sigma}(r)}{\mathrm{tr}\widehat{\Sigma}(r)},
\frac{\widehat{\Sigma}(x)}{\mathrm{tr}\widehat{\Sigma}(x)}\right),
\label{eq:cov-error}
\end{equation}
where $\mathrm{tr}$ is the matrix trace. The primary distance was the Frobenius norm of the difference between the two trace-normalized matrices. Log-Euclidean distance instead takes the Frobenius norm of their matrix-logarithm difference. The affine-invariant Riemannian metric (AIRM) uses the matrix logarithm after whitening one covariance by the other. Substituting these distances for $d$ tests whether method ordering depends on covariance geometry; Eqs.~\eqref{eq:s-frob}--\eqref{eq:s-airm} give the exact formulas. Each estimator was applied before trace normalization. Minimum eigenvalues and numerical ranks assessed positive definiteness and rank deficiency. Condition numbers (maximum-to-minimum eigenvalue ratios) and their finite fraction assessed numerical stability (Table~\ref{tab:s8}).

For a learned-method reconstruction $r_L$, a spherical-spline reconstruction $r_S$, and error metric $M$, we report $\modeldiff=M(r_L,x)-M(r_S,x)$. A positive value means that spherical-spline interpolation has lower error.

To compare training masks, we report $\traindiff=M(r_{\mathrm{channel}},x)-M(r_{\mathrm{sample}},x)$, where the two reconstructions come from the same model architecture trained with complete-channel or sample-wise masks. A negative value indicates lower error after complete-channel training.

An auxiliary analysis tested whether movement toward a calibration-reference covariance centroid (corrupted minus reconstructed distance to the centroid fitted on reference trials; positive values indicate closer alignment) could proxy target recovery across 16 definitions combining two artifact policies, four reference groupings, and two geometries (Frobenius arithmetic and log-Euclidean means). A proxy required participant-mean Spearman correlation $\ge 0.80$ with target-covariance recovery and top-method agreement $\ge 0.75$ in at least five of six missingness conditions (Appendix~\ref{app:methods}).

\subsection{Downstream Classification and Held-Out Selection}
\label{sec:downstream}

The planned FBCSP-LDA evaluator~\cite{ang2012,lotte2018} did not meet its prespecified performance criteria on fully observed data, so reconstructed trials were not evaluated with it. Appendix~\ref{app:methods}, Table~\ref{tab:s5}, and Fig.~\ref{fig:s4} report the thresholds, achieved accuracies, implementation audit, and all-Session-T positive control. We instead used a separately specified secondary covariance-based classifier: fourth-order zero-phase 8--30-Hz Butterworth filtering, OAS covariance estimation, Riemannian tangent-space projection, and multinomial logistic regression ($C=1$)~\cite{barachant2012,yger2017}. Unlike the reconstruction-error calculation, this classifier pipeline did not trace-normalize the covariance matrices before tangent-space projection.

For BCI, a separate classifier was fitted to all 288 fully observed Session-T trials from each participant, including trials previously reserved for FBCSP-LDA, and evaluated on that participant's 288 Session-E trials. The fitted classifier remained unchanged during reconstruction evaluation. The classifier, outcomes, and multiplicity procedure were specified before initial reconstructed-trial scoring and retained after ZUNA correction; the fully observed-data check did not enter selection or inference. Balanced accuracy was the unweighted mean recall across classes. Prediction-change rate was the fraction of all trials for which the reconstructed-signal prediction differed from the fully observed prediction. Correct-prediction loss rate was the fraction of all trials classified correctly when fully observed but incorrectly after reconstruction. Its denominator was all evaluation trials, not only the initially correct trials. These outcomes distinguish prediction preservation from classification accuracy.

For held-out BCI method selection, we reused the completed LOSO checkpoints. In each outer fold, models fitted on Session T from eight participants reconstructed Session E from those eight participants and the ninth participant. The eight selection participants selected the method with the lowest participant-mean MAE, OAS Frobenius error, or prediction-change rate, and each selected method was evaluated in the ninth participant. Seeds were averaged within participant before selection. The evaluation participant was excluded from study-trained reconstruction-model fitting, normalization-statistic estimation, covariance-reference estimation, and method selection. Spherical-spline interpolation required no fitting, and corrected frozen ZUNA outputs were reused. The evaluation participant's classifier nevertheless used that participant's fully observed Session-T calibration data. The three outcomes and their multiplicity structure were specified before the additional fold-specific reconstructions were evaluated.

We used the same outer-fold procedure for the 30 held-out PhysioNet participants. For each participant, a binary tangent-space classifier was fitted on fully observed runs 4 and 8 and evaluated on run 12, yielding 447 evaluation trials across participants. In each outer fold, the other 29 participants selected a method using run-12 MAE, OAS Frobenius error, or prediction-change rate; the selected method was evaluated on the remaining participant's run-12 trials. Selection was performed separately for eight and 16 missing channels. All study-trained reconstruction models had been fitted on the separate 79-participant pool. The PhysioNet downstream plan, specified after reconstruction comparisons but before inspecting classifier or selection outcomes and retained after ZUNA correction, required the 95\% confidence interval (CI) for fully observed mean balanced accuracy to exceed binary chance (0.5), without entering selection or inference.

To examine whether participants with weak fully observed classification performance affected the result, a sensitivity analysis excluded the six PhysioNet participants whose run-12 balanced accuracy did not exceed 0.5. Method selection was then repeated among the remaining 24 participants, using 23 to select the method in each outer fold. A separate sensitivity analysis removed ZUNA from the candidate set before repeating method selection.

\subsection{Statistical Analysis}
\label{sec:statistics}

Trial metrics were first averaged within each participant and seed, then across seeds to obtain one value per participant for paired comparison. We used 10,000-replicate percentile 95\% bootstrap CIs. Participant-by-seed intervals independently resampled participants and seeds; PhysioNet ZUNA and the BCI coordinate sensitivity used one inference seed and participant-only resampling. Two-sided Wilcoxon signed-rank tests used Benjamini--Hochberg (BH) correction~\cite{benjamini1995}. Fixed-method families grouped model contrasts and missing-channel levels within an endpoint; Appendix~\ref{app:methods} specifies their membership. CIs summarize effect-size uncertainty under the stated resampling procedure, whereas BH-adjusted $q$ values summarize multiplicity-adjusted tests. Counts of participants with positive or negative differences were descriptive and did not determine statistical significance.

For held-out method selection, differences in prediction-change rate and correct-prediction loss rate were calculated as the outcome under MAE- or Frobenius-based selection minus that under prediction-change-based selection. Balanced-accuracy loss used the reverse subtraction. Thus, positive values always indicated worse performance under MAE- or Frobenius-based selection. Each outcome and dataset had a four-test family: two selection contrasts at two missing-channel levels.

We retained 10,000 participant-bootstrap replicates, paired Wilcoxon tests, and BH correction for these outer-fold contrasts, conditional on the realized fitted models and selected methods. The calculations hold model fits and method choices fixed. They do not account for fitting or selection uncertainty, or dependence arising from overlapping selection cohorts and shared BCI training participants~\cite{bengio2004}. The intervals and nominal $q$ values therefore describe the observed fold contrasts rather than calibrated population-level generalization uncertainty. Interpretation emphasizes effect sizes, fold choices, and sensitivity analyses. Wilcoxon tests discarded zero differences, used exhaustive sign permutations for at most 13 nonzero participant pairs, and otherwise used asymptotic $p$ values without continuity correction.

\section{Results}
\label{sec:results}
\subsection{Signal and Covariance Criteria Favor Different Methods}

\begin{figure}[!htbp]
\centering
\includegraphics[width=\textwidth]{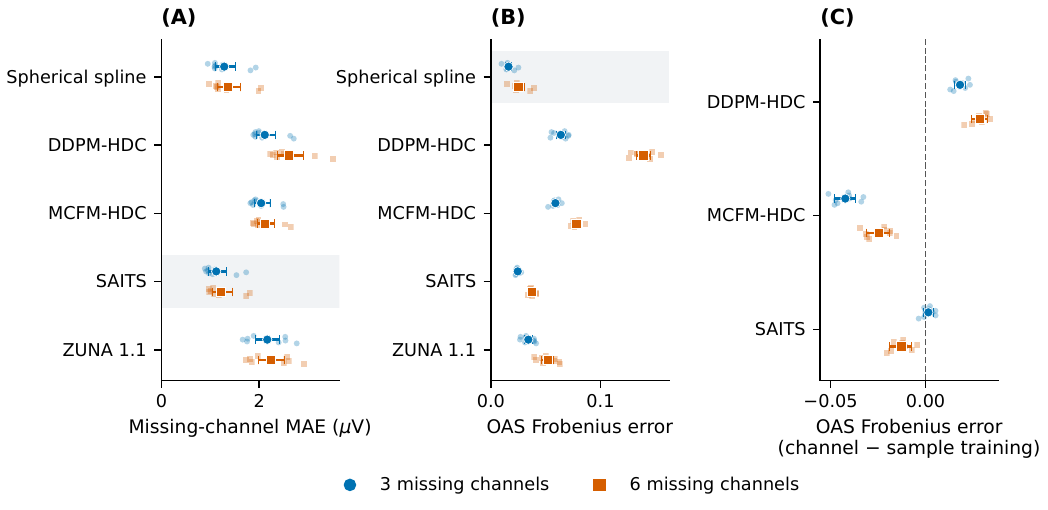}
\caption{Signal-reconstruction and covariance errors in BCI Competition IV 2a. (A) Absolute missing-channel MAE. (B) Absolute OAS Frobenius target-covariance error. Shading identifies the lowest-mean method in (A) and (B). (C) Complete-channel minus sample-wise training error, $E_{\mathrm F}(r_{\mathrm{channel}},x)-E_{\mathrm F}(r_{\mathrm{sample}},x)$; negative values favor complete-channel training. Small points show participant means after averaging three model-training or ZUNA inference seeds. Large markers show means. Bars in (A) and (B) show participant-bootstrap 95\% CIs after seed averaging; bars in (C) independently resample participants and seeds. Blue circles denote three missing channels; orange squares denote six.}
\label{fig:training}
\end{figure}

The method with the lowest signal error was not the method with the lowest covariance error. With three and six missing BCI channels, SAITS had lower MAE than spherical splines in all nine participants: mean MAE fell from 1.2845 to 1.1213~$\mu$V and from 1.3557 to 1.2225~$\mu$V, reductions of 12.7\% and 9.8\%, respectively (Fig.~\ref{fig:training}(A)). All other learned methods had higher MAE than spherical splines (Table~\ref{tab:s6}). The SAITS MAE advantage also appeared in BCI LOSO and PhysioNet (Fig.~\ref{fig:s6} and Table~\ref{tab:s9} for PhysioNet).

By contrast, spherical splines had the lowest BCI OAS Frobenius error at both loss levels (0.0161 and 0.0252; Fig.~\ref{fig:training}(B)). All nine participant means favored spherical splines over each study-trained model ($q=0.0039$ for all six contrasts; Table~\ref{tab:s2}). Across three inference seeds, ZUNA also had higher Frobenius error in every BCI participant (mean differences 0.0181 and 0.0266; $q=0.0078$ for both; Fig.~\ref{fig:s8}). Removing coordinate clipping reduced ZUNA MAE and Frobenius error at both loss levels, but both errors remained higher than for spherical splines (Table~\ref{tab:s12}).

Matching the training mask to the test missingness had model-specific effects. Complete-channel training increased DDPM-HDC Frobenius error and reduced MCFM-HDC error at both loss levels. For SAITS, the interval included zero with three missing channels and favored complete-channel training with six (Fig.~\ref{fig:training}(C), Table~\ref{tab:s1}).

\subsection{Method Ordering Depends on Covariance Geometry}

\begin{figure}[!htbp]
\centering
\includegraphics[width=\textwidth]{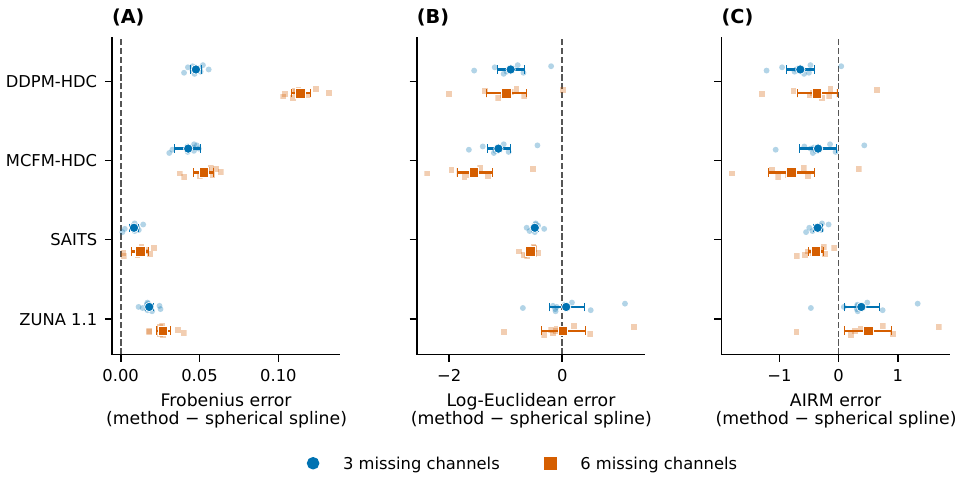}
\caption{Covariance-error differences relative to spherical-spline interpolation in BCI. (A) OAS Frobenius distance. (B) OAS log-Euclidean distance. (C) OAS affine-invariant Riemannian distance (AIRM). Each axis shows $E_d(r_L,x)-E_d(r_S,x)$ for the indicated distance: positive values favor spherical-spline interpolation. All panels use the same reconstructions and OAS covariance estimates. Small points show participant means after seed averaging; large markers show means; bars show participant-by-seed bootstrap 95\% CIs. Blue circles denote three missing channels; orange squares denote six.}
\label{fig:geometry}
\end{figure}

The Frobenius ordering did not survive a change of distance. Under the log-Euclidean and affine-invariant distances, all three study-trained models had negative contrasts relative to spherical splines at both loss levels, reversing their mean ordering (Fig.~\ref{fig:geometry}). ZUNA did not show this reversal: its log-Euclidean intervals included zero and its AIRM means were positive ($q=0.0729$ at both levels). Ledoit--Wolf estimates showed the same broad pattern (Table~\ref{tab:s3} and associated source data). The reversal did not reflect ill-defined distances, because all OAS and Ledoit--Wolf matrices were full rank with finite condition numbers (Table~\ref{tab:s8}). The different rankings therefore arose from well-defined distances applied to the same reconstructions.

\subsection{Covariance Recovery Across Participants and Datasets}

\begin{figure}[!htbp]
\centering
\includegraphics[width=\textwidth]{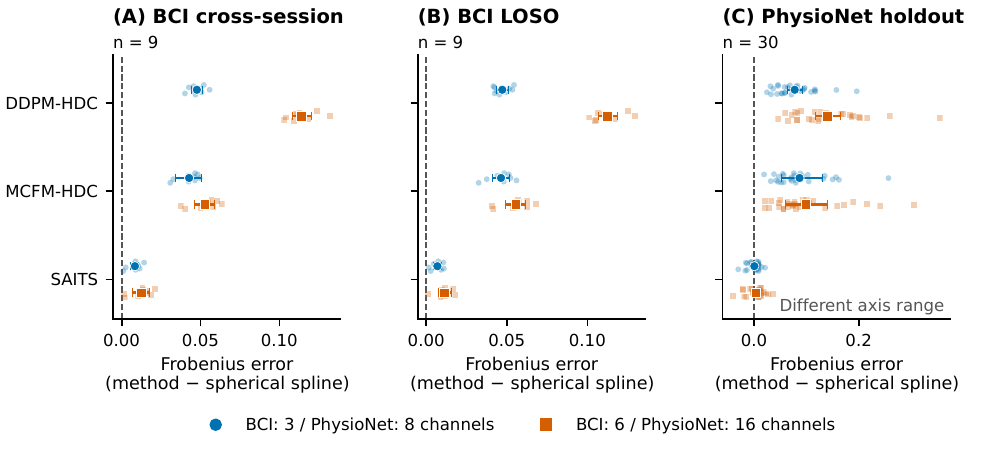}
\caption{OAS Frobenius-error differences across participant and dataset evaluations. (A) Cross-session BCI. (B) BCI LOSO. (C) PhysioNet participants excluded from fitting the three study-trained models. Axes show $E_{\mathrm F}(r_L,x)-E_{\mathrm F}(r_S,x)$; positive values favor spherical-spline interpolation. Small points show participant means after seed averaging; large markers show means; bars show participant-by-seed bootstrap 95\% CIs. Blue circles denote three missing BCI channels or eight missing PhysioNet channels; orange squares denote six or 16, respectively. Panel C uses a different numerical axis range.}
\label{fig:generalization}
\end{figure}

Every BCI LOSO participant had higher OAS Frobenius error with each study-trained model than with spherical splines at both loss levels (Fig.~\ref{fig:generalization}(B), Table~\ref{tab:s2}).

After training from scratch on the separate PhysioNet cohort, DDPM-HDC and MCFM-HDC had higher Frobenius error than spherical splines in all 30 held-out participants at both loss levels. The SAITS intervals included zero, with positive contrasts in 17 and 20 participants at eight and 16 channels (Fig.~\ref{fig:generalization}(C)).

On PhysioNet, DDPM-HDC and MCFM-HDC log-Euclidean and AIRM intervals included zero. SAITS had lower log-Euclidean error in all 30 participants and lower AIRM error in 28 and 26 at the two loss levels. Fig.~\ref{fig:s6} and Table~\ref{tab:s9} show MAE and the three OAS covariance distances, and the Table~\ref{tab:s9} source data also report RMSE and Ledoit--Wolf results.

Observed-only ZUNA had higher MAE and OAS Frobenius error than spherical splines at both PhysioNet loss levels (Fig.~\ref{fig:s8} and Table~\ref{tab:s11}).

\subsection{No Selection Criterion Transfers Consistently to Held-Out Participants}

The fixed classifiers decoded fully observed data above chance on average. BCI Session-E mean balanced accuracy was 67.2\% (participant range 47.6--81.6\%), and PhysioNet run-12 balanced accuracy averaged 68.6\% (95\% CI 62.4--74.9\%; Fig.~\ref{fig:s10}(A)). All reconstructions reduced mean BCI balanced accuracy, and ZUNA and spherical splines showed no clear difference in balanced accuracy or prediction-change rate after multiplicity correction (Fig.~\ref{fig:s9}).

The three criteria selected different methods (Table~\ref{tab:selection-summary}). In BCI, MAE selected SAITS and Frobenius error selected spherical splines in every fold, whereas prediction-change selection chose DDPM-HDC at three missing channels and either DDPM-HDC or MCFM-HDC at six. In PhysioNet, MAE selected SAITS throughout; prediction-change selection chose DDPM-HDC at eight missing channels and three different methods across folds at 16.

\begin{figure}[!htbp]
\centering
\includegraphics[width=\textwidth]{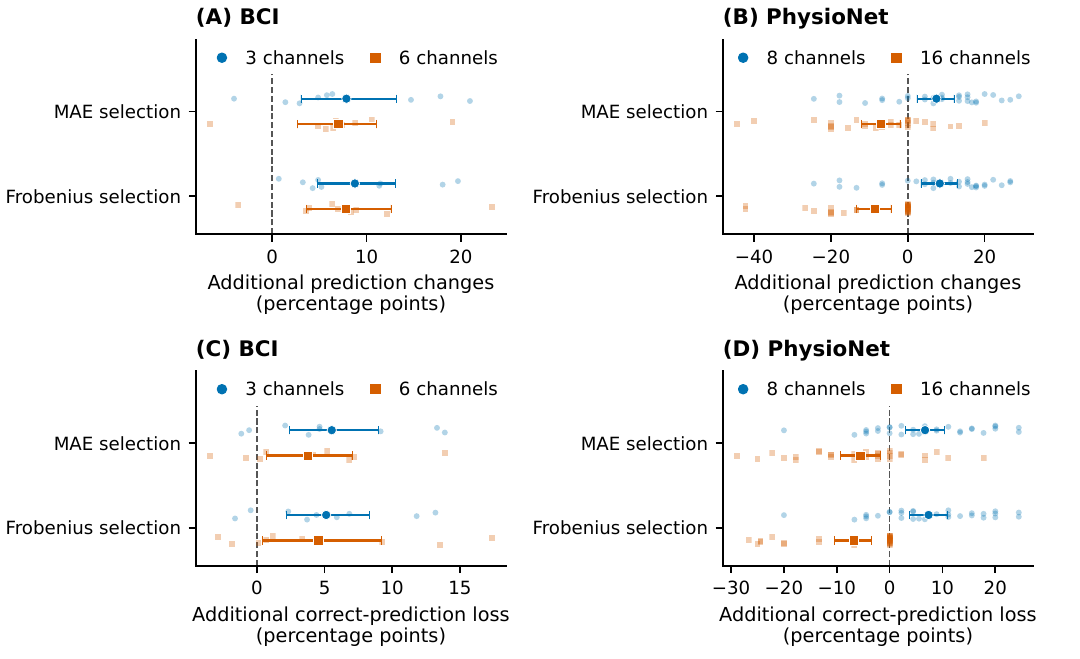}
\caption{Held-out outcomes of reconstruction-method selection in BCI and PhysioNet. (A),(B) Additional prediction changes under MAE- or Frobenius-based selection relative to prediction-change-based selection in BCI and PhysioNet, respectively. (C),(D) Additional correct-prediction loss under the same comparisons. Positive percentage-point differences indicate worse outcomes. Small points show outer participants; large markers show means; bars show 95\% participant-bootstrap intervals conditional on realized fold contrasts. These intervals omit fitting and selection uncertainty and do not model fold dependence. Blue circles and orange squares denote the lower and higher channel-loss levels, with counts specified in each panel. Participant exclusion and classifier calibration follow Section~\ref{sec:downstream}. Tables~\ref{tab:selection-summary} and \ref{tab:selection-effects} report method choices and MAE-selection effects, including balanced accuracy. Figs.~\ref{fig:s9} and~\ref{fig:s10} provide classifier checks and additional outcomes.}
\label{fig:downstream}
\end{figure}

In three of four conditions, selecting by MAE reduced prediction preservation in the held-out participant. Relative to prediction-change selection, MAE selection yielded prediction-change rates 7.9 and 7.0 percentage points higher with three and six missing BCI channels, and correct-prediction loss rates 5.5 and 3.8 points higher (Fig.~\ref{fig:downstream}(A),(C)). With eight missing PhysioNet channels, the prediction-change rate was 7.4 points higher. With 16, the direction reversed: the prediction-change rate was 6.9 points lower under MAE selection, and correct-prediction loss and the Frobenius-selection contrasts also reversed direction (Fig.~\ref{fig:downstream}(B),(D)). Table~\ref{tab:selection-effects} gives conditional intervals and balanced-accuracy losses, and Tables~\ref{tab:s13}, \ref{tab:s14}, and~\ref{tab:s17} give the nominal paired analyses.

\begin{table}[!htbp]
\caption{Reconstruction Methods Selected by Each Criterion}
\label{tab:selection-summary}
\centering
\footnotesize
\setlength{\tabcolsep}{4.0pt}
\begin{tabular*}{\textwidth}{@{\extracolsep{\fill}}lcccc@{}}
\toprule
Dataset & \shortstack{Missing\\channels} &
\shortstack{Signal recovery\\(MAE)} &
\shortstack{Covariance recovery\\(OAS Frobenius)} &
\shortstack{Prediction preservation\\(prediction change)} \\
\midrule
BCI IV 2a & 3  & SAITS & Spherical spline & DDPM-HDC \\
\addlinespace[1.8pt]
BCI IV 2a & 6  & SAITS & Spherical spline & \rowstack{DDPM-HDC (4/9)\\MCFM-HDC (5/9)} \\
\addlinespace[1.8pt]
PhysioNet & 8  & SAITS & \rowstack{Spherical spline (17/30)\\SAITS (13/30)} & DDPM-HDC \\
\addlinespace[1.8pt]
PhysioNet & 16 & SAITS & Spherical spline & \rowstack{Spherical spline (19/30)\\ZUNA 1.1 (6/30)\\DDPM-HDC (5/30)} \\
\bottomrule
\end{tabular*}
\par\vspace{4pt}
\noindent\parbox{\textwidth}{\footnotesize Parentheses give fold counts when selections varied; other methods were selected in every fold. Selection and evaluation procedures are defined in Section~\ref{sec:downstream}.}
\end{table}

\begin{table}[!htbp]
\caption{Held-Out Outcome Differences Under MAE-Based Selection}
\label{tab:selection-effects}
\centering
\footnotesize
\setlength{\tabcolsep}{4.0pt}
\begin{tabular*}{\textwidth}{@{\extracolsep{\fill}}lcccc@{}}
\toprule
Dataset & \shortstack{Missing\\channels} &
\shortstack{Prediction-change increase\\95\% bootstrap interval} &
\shortstack{Correct-prediction-loss increase\\95\% bootstrap interval} &
\shortstack{Balanced-accuracy loss\\95\% bootstrap interval} \\
\midrule
BCI IV 2a & 3 & 7.9 [3.0, 13.1] &
5.5 [2.4, 9.0] & 3.8 [0.7, 6.8] \\
BCI IV 2a & 6 & 7.0 [2.7, 11.1] &
3.8 [0.7, 7.0] & 1.1 [$-3.0$, 5.4] \\
PhysioNet & 8 & 7.4 [2.4, 12.0] &
6.7 [3.0, 10.4] & 6.2 [1.7, 10.5] \\
PhysioNet & 16 & $-6.9$ [$-12.1$, $-2.1$] &
$-5.6$ [$-9.4$, $-1.7$] & $-3.7$ [$-8.0$, 0.4] \\
\bottomrule
\end{tabular*}
\par\vspace{4pt}
\noindent\parbox{\textwidth}{\footnotesize Values are percentage-point differences relative to prediction-change selection; positive values indicate worse outcomes. Brackets give conditional 95\% bootstrap intervals, excluding fitting/selection uncertainty and fold dependence (Section~\ref{sec:statistics}).}
\end{table}

\subsection{Sensitivity Analyses}

In the 24-participant above-chance sensitivity analysis, the prediction-change differences under MAE-based selection were 6.4 and $-1.4$ percentage points at eight and 16 missing channels. Correct-prediction-loss differences were 6.1 and $-0.7$ points (Table~\ref{tab:s15}). Without ZUNA, prediction-change differences under MAE-based selection were unchanged in BCI and eight-channel PhysioNet loss; the 16-channel PhysioNet difference was $-3.3$ points (Table~\ref{tab:s16}). Both sensitivity analyses retained a negative mean at 16 channels, but reduced its magnitude, and both corresponding intervals included zero. Thus, the severe-loss reversal was attenuated by participant restriction and candidate exclusion.

The primary Frobenius contrasts retained their sign after expert-marked trials were excluded and, for the three study-trained models, under participant-persistent channel masks (Figs.~\ref{fig:s1} and~\ref{fig:s7}). Calibration-reference movement was not a consistent proxy for target recovery, and agreement on the best method varied across additional missingness mechanisms (Figs.~\ref{fig:s2} and~\ref{fig:s3}). The planned FBCSP-LDA evaluator did not meet its fully observed-data criteria; its implementation audit and positive control are reported in Fig.~\ref{fig:s4}. The downstream results use the separately specified tangent-space classifier described in Section~\ref{sec:downstream}.

Changed predictions had higher mean OAS AIRM errors than stable predictions for DDPM-HDC, SAITS and ZUNA at both BCI loss levels (all $q\leq0.0279$). MCFM-HDC contrasts had $q>0.05$. These within-method associations do not establish transfer of an AIRM-based selection rule.

\section{Discussion}
\label{sec:discussion}

Reconstruction methods for missing EEG channels are usually ranked by how closely they recover the signal. Here, that ranking did not identify the method that best preserved the predictions of a fixed covariance-based decoder. Signal error, Frobenius covariance error and prediction-change rate each selected a different method, and the covariance ordering reversed between the Frobenius and log-based distances. Moreover, no criterion transferred consistently to participants excluded from selection: prediction-change selection yielded fewer held-out prediction changes than MAE selection in three of four conditions, but more with 16 missing PhysioNet channels. Because the changes included both newly incorrect and newly correct predictions, prediction preservation and balanced accuracy could also diverge.

Two properties of the methods may contribute to these divergences, although neither was tested directly. First, a deterministic imputer trained to minimize pointwise error approximates the conditional mean of the missing signal, which lowers MAE but can attenuate signal variance; stochastic generative samplers instead draw signals with more realistic variance at the cost of higher pointwise error, a trade-off between distortion and distributional fidelity described for image restoration~\cite{blau2018}. Because covariance-based decoders operate on second-order statistics, a method with higher MAE could in principle distort the classifier's features less. This account is consistent with SAITS minimizing MAE while prediction-change selection favored DDPM-HDC or MCFM-HDC in three conditions. Second, spherical-spline interpolation expresses each missing channel as a linear combination of the observed channels, so the reconstructed sample covariance loses rank and its smallest eigenvalues are set largely by shrinkage. The Frobenius distance is dominated by high-variance directions, whereas the log-Euclidean and affine-invariant distances weight relative errors in all eigen-directions, including low-variance ones. This difference offers one explanation for why splines ranked first under the Frobenius distance but below the study-trained models under the log-based distances in BCI. Both accounts are hypotheses that could be tested by comparing reconstructed-channel variance and covariance eigenspectra across methods.

The reversal at 16 missing PhysioNet channels shows that prediction-based selection is itself fragile when candidates are nearly tied (Table~\ref{tab:s18}). Spherical-spline interpolation, ZUNA and DDPM-HDC had cohort-mean prediction-change rates of 28.0--28.6\%, yet the method selected fold by fold averaged 36.6\% in the held-out participants. The selected method had a minimum rank of four or five among the five candidates in 20 of 30 held-out participants, and four additional participants were tied across ranks three and four. A small selection margin alone does not explain this result: the median selection-set gap was 0.345 percentage points, similar to the 0.362 points in six-channel BCI loss, where the mean selection contrast had the opposite direction. Finite sampling is a plausible contributor, because PhysioNet downstream evaluation comprised 447 trials across 30 participants (about 15 each on average), so participant-level rates and ranks are imprecise. The diagnostics cannot separate this variation from participant heterogeneity, do not establish a cause and do not validate retrospective cohort-wide selection. The reversal weakened, and its intervals included zero, when participants at or below chance were excluded or ZUNA was removed from the candidate set.

Prior learned and source-informed reconstruction studies varied in corpora, objectives, montages, and evaluation metrics~\cite{dong2021,svantesson2021,cai2025,warner2026zuna,warner2026zuna11,kang2026,liu2026srgdiff}; TGSD and SRGDiff contribute new models reporting both reconstruction and downstream scores. Here, we instead evaluated whether methods selected by MAE, Frobenius error, or prediction-change rate preserve classifier predictions in held-out participants excluded from selection and study-model fitting.

Matching the training and test missingness distributions produced model-specific outcomes, so transfer depends partly on the training missingness. Architecture, objective, optimization, and sampling varied jointly across evaluated implementations; conclusions therefore remain at the model level.

Shrinkage enabled Riemannian comparisons on positive-definite matrices~\cite{barachant2012,moakher2005,arsigny2007,congedo2017,yger2017}. Because the tangent-space classifier itself applies a matrix logarithm, log-based covariance errors might be expected to track prediction changes more closely than Frobenius error. Changed predictions did have higher mean AIRM errors than stable predictions for DDPM-HDC, SAITS and ZUNA, but this within-method association does not show that an AIRM-based rule would select well across methods. Only OAS Frobenius error was tested as a covariance-based selection rule in held-out participants; transfer under log-Euclidean or AIRM selection remains open.

Several limitations bound these conclusions. First, the evidence comes from two public motor-imagery datasets and participant-specific classifiers evaluated offline. BCI Competition IV 2a has nine participants, and PhysioNet differs from it in montage, sampling rate, task and scale, making it a heterogeneous evaluation rather than a matched replication; clinical validity remains untested. Second, the selection results apply to the reconstruction methods evaluated here. Study-trained models used 1,512 fitting trials and final-epoch checkpoints without independent validation, and recent EEG-specific methods, including TGSD, TopoDiff, SRGDiff and ScalpINR, were not evaluated~\cite{kang2026,yao2026topodiff,liu2026srgdiff,liu2026scalpinr}. Third, ZUNA results reflect our post-audit observed-only adaptation (estimated missing-channel scale; three BCI seeds and one PhysioNet seed from one checkpoint), which replaced a target-dependent initial pipeline. Because BCI IV 2a pretraining membership is unresolved and PhysioNet/BCI2000 appeared in ZUNA's published evaluation~\cite{warner2026zuna}, participant exclusion does not establish pretraining independence.

Fourth, channel loss was simulated. The masks represented uniformly sampled trial-varying and participant-persistent loss, and held-out method selection used only trial-varying masks. Clustered dropout, fixed low-density montages and natural electrode failures were outside this evaluation. Fifth, reconstruction metrics used 1--40-Hz trace-normalized covariance, whereas classifiers used 8--30-Hz OAS tangent-space features without trace normalization. Differences between covariance error and prediction preservation therefore reflect differences in both processing and metric definition. Finally, selection intervals and nominal paired tests condition on realized fold outputs, and overlapping folds are not independent replications. Calibrated generalization inference would require a dependence-aware design or separate selection and evaluation cohorts. The participant-level heterogeneity in method rankings is consistent with other evidence that missingness and processing choices affect imputation and EEG benchmarks~\cite{du2024tsibench,clayson2021}.

\section{Conclusion}

Signal, covariance and prediction criteria selected different methods for reconstructing missing EEG channels, and the covariance ranking itself depended on the distance used. Selecting by prediction-change rate yielded fewer held-out prediction changes than selecting by MAE in three of four dataset--channel-loss conditions, but the direction reversed under 16-channel PhysioNet loss, where candidates were nearly tied and fold-wise choices were unstable. Low reconstruction error is therefore not sufficient evidence that a reconstruction method will preserve the behavior of a calibrated covariance-based decoder. For deployment after participant-specific calibration, we recommend validating the selection rule, and not only the selected method, in held-out participants under the intended channel-loss conditions and classifier pipeline; reporting the selection margin among candidates; and reporting prediction preservation separately from decoding accuracy.

\section*{Data and Code Availability}

BCI Competition IV 2a (\url{https://www.bbci.de/competition/iv/}) and PhysioNet EEG Motor Movement/Imagery v1.0.0 (\url{https://doi.org/10.13026/C28G6P}) are publicly available. Code, corrected source tables, the inference adaptation, provenance, study-trained checkpoints, and training histories are available at \url{https://github.com/jiwoonl/eeg-reconstruction-benchmark}.

\section*{Acknowledgment}

This work was supported by the Ministry of Trade, Industry \& Energy (MOTIE, Korea) through the Technology Innovation Program (RS-2022-00154678, Development of Intelligent Sensor Platform Technology for Connected Sensor) and by the Korean Ministry of Science and ICT through the IITP--ITRC grant (IITP-2026-RS-2022-00156225).

OpenAI Codex assisted with manuscript drafting, figure-generation code, and software testing. The authors retain responsibility for the work and final approval.

\bibliographystyle{IEEEtran}
\bibliography{references}

\FloatBarrier
\clearpage
\appendix
\setcounter{figure}{0}
\setcounter{table}{0}
\setcounter{equation}{0}
\renewcommand{\thefigure}{A\arabic{figure}}
\renewcommand{\thetable}{A\arabic{table}}
\renewcommand{\theequation}{A\arabic{equation}}
\renewcommand{\theHfigure}{A\arabic{figure}}
\renewcommand{\theHtable}{A\arabic{table}}
\renewcommand{\theHequation}{A\arabic{equation}}

\phantomsection
\addcontentsline{toc}{section}{Appendix}
{\Large\bfseries Appendix\par}
\vspace{0.25em}

\section{Additional Methods}
\label{app:methods}

\subsection{Analysis Overview and Reproducibility}

We performed 18 cross-session brain--computer interface (BCI) model-training runs (three models, two masking strategies, and three seeds), 81 leave-one-subject-out (LOSO) runs (three models, three seeds, and nine held-out participants), and nine PhysioNet runs (three models and three seeds). The models were a denoising diffusion probabilistic model with hard data consistency (DDPM-HDC), masked conditional flow matching with hard data consistency (MCFM-HDC), and Self-Attention-based Imputation for Time Series (SAITS). ZUNA 1.1 was evaluated without fine-tuning, using three inference seeds in BCI and one in PhysioNet; a separate BCI sensitivity analysis changed only montage scaling. In complete-channel conditions, selected channels remained missing for the full trial.

The same evaluation mask was applied to every method and seed for each trial, and observed samples were restored to every method's output before metric calculation. The reconstruction and covariance comparisons used fixed evaluation masks, seeds, and analysis settings. The oracle approximating shrinkage (OAS) tangent-space BCI classifier was specified after the initial reconstruction comparison but before initial reconstructed-trial scoring and is therefore reported as a secondary analysis. Covariance-reference estimation supported the auxiliary proxy analysis; it was distinct from participant-specific classifier calibration.

On September 4, 2026, an audit found that the original ZUNA preprocessing and inverse scaling used hidden evaluation-target values. All ZUNA results and dependent classifier, selection, and sensitivity results reported here were recomputed after correcting that information boundary. The correction protocol was recorded after discovery and before inspecting corrected reconstruction outcomes; it was not an original preregistration. Earlier dated plans and submission archives remain unchanged historical records. Their secondary-analysis chronology describes the initial analyses, not a preregistered corrected experiment. The correction reused study-trained-model and spherical-spline outputs, masks, participants, classifier specifications, selection rules, and multiplicity families without tuning to corrected outcomes.

Benjamini--Hochberg (BH) correction used separate families for each specified comparison. Study-trained-model contrasts and training-mask contrasts each contained three models at two missing-channel levels for one endpoint (six tests per family). Each dataset-specific ZUNA family combined eight endpoints---mean absolute error (MAE), root mean squared error (RMSE), and OAS and Ledoit--Wolf Frobenius, log-Euclidean, and affine-invariant Riemannian metric (AIRM) errors---at two levels (16 tests). Downstream model-versus-spherical-spline families contained four models at two levels for each outcome (eight tests). Changed-versus-stable prediction associations included five methods at two missing-channel levels for each covariance endpoint (10 tests). Held-out selection families and their conditional interpretation are described separately below.

Paired differences were rounded to 12 decimal places before Wilcoxon ranking to preserve ties that differed only at floating-point precision. Two-sided Wilcoxon signed-rank tests discarded zero differences, used exhaustive sign permutations for at most 13 participant pairs, and otherwise used asymptotic $p$ values without continuity correction. A post-analysis reproducibility amendment in the reviewer archive documents this deterministic implementation change and its comparison with the originally recorded SciPy-default procedure. In that historical, pre-correction comparison, no participant-held-out selection contrast crossed the $q<0.05$ boundary; this statement does not describe the effects of correcting ZUNA.

\subsection{Training Masks and Model Configuration}
\label{sup:training}

The training seeds were 20260512, 20260522, and 20260601. In the sample-wise BCI condition, each channel--time sample was independently masked with probability 0.50. In complete-channel training, the number of missing channels was sampled with equal probability from three or six for BCI and from eight or 16 for PhysioNet. Conditional on that count, channels were sampled uniformly without replacement and remained missing for the entire training trial. Masks were generated anew for each trial in each minibatch; they were not fixed across epochs. The cross-session BCI comparison used both strategies, whereas BCI LOSO and PhysioNet used complete-channel masks only.

All three models used 60 epochs, a batch size of eight, and Adam with a learning rate of $10^{-3}$. The bundled implementation applies weight decay of $10^{-6}$ to DDPM-HDC and MCFM-HDC; the SAITS adapter uses Adam without an additional weight-decay term. Channel-wise normalization statistics were estimated from the model-fitting trials only. DDPM-HDC and MCFM-HDC received the current state, observed signal, binary mask, and time; SAITS received the masked signal and its observation mask. Evaluation used the final-epoch checkpoint rather than a checkpoint selected from evaluation outcomes.

The input dimensionality changed the parameter count. DDPM-HDC and MCFM-HDC each had 277,206 parameters for BCI and 288,000 for PhysioNet; SAITS had 164,496 and 198,784, respectively. Table~\ref{tab:s4} summarizes the BCI training histories. Dataset-specific run records, parameter counts, and checkpoint checksums are retained in \path{model_run_provenance.csv}.

DDPM-HDC and MCFM-HDC used weight decay of $10^{-6}$ and the same temporal-backbone architecture: a $1\times1$ input projection to 64 hidden channels, four residual one-dimensional convolution blocks with kernel size 15 and dilations 1, 2, 4, and 8, and a $1\times1$ output projection. The blocks used group normalization, sigmoid linear unit (SiLU) activation, and 0.1 dropout. The backbone had 277,206 parameters for 22-channel BCI input and 288,000 for 64-channel PhysioNet input.

DDPM-HDC used a 50-step linear $\beta$ schedule from $10^{-4}$ to 0.02, uniformly sampled training timesteps, and a missing-region noise-prediction loss. MCFM-HDC used an optimal-transport conditional flow path with zero path noise, a missing-region velocity loss, and 50-step Euler integration from Gaussian noise. Both backbones received the current state, observed signal, binary mask, and time. SAITS used model and inner dimensions of 64 and 128, four attention heads, and two groups. Each fit used its final-epoch checkpoint; checkpoint and hyperparameter choices were fixed independently of evaluation outcomes. Fig.~\ref{fig:s5} and Table~\ref{tab:s4} report training histories and dataset-specific parameter counts. The retained histories describe training loss rather than validation-based checkpoint selection.

\subsection{Trial-Varying Channel Masks}

For each target trial and missing-channel level, a deterministic pseudorandom generator sampled the requested number of channels uniformly without replacement. The generator was indexed by trial and dropout count, making the sampled subset reproducible. All time samples from each selected channel were removed. The same subset was applied to every method, model-training seed, and ZUNA inference seed for that trial. Thus, paired method comparisons used identical missing observations, while different trials could have different spatial masks.

The three-channel BCI condition used 1,259 distinct subsets across 2,592 trials from the 1,540 possible three-of-22 combinations. The six-channel condition used 2,542 distinct subsets from 74,613 possible six-of-22 combinations. PhysioNet used 1,341 distinct subsets for all 1,341 trials at both eight-of-64 and 16-of-64 dropout. Channel-level exposure counts and mask checksums are provided in Table~\ref{tab:s7} and the accompanying source data.

\subsection{Persistent Session-Level Channel Masks}

To represent a channel failure that persists through a recording session, a separate BCI sensitivity analysis kept one subset missing throughout each participant's Session-E trials. A deterministic generator produced three subsets for each participant and missing-channel level, with either three or six missing channels. Each subset was applied to spherical-spline interpolation and all three complete-channel-trained models, using the same masks across seeds. Cross-session BCI checkpoints were reused. Trial and pattern-replicate metrics were averaged within participant and training seed before the participant-level summaries and bootstrap analyses. This analysis evaluated reconstruction metrics rather than held-out method selection. ZUNA sampling and coordinate sensitivities were evaluated separately.

\subsection{Pretrained ZUNA Inference}

ZUNA 1.1 used fixed public software and model-weight versions with an observed-only preprocessing correction. Missing samples were set to zero before FIF input creation and again before native filtering and resampling, so hidden target values were unavailable to these operations. The released 256-Hz resampling, 0.5-Hz FIR high-pass filter, amplitude scaling, clipping to $[-1,1]$, and 50 diffusion steps were retained. Earlier wrapper metadata incorrectly recorded the native high-pass setting as null; the corrected provenance identifies the filter actually used.

After native filtering and resampling, each model segment used the sample-wise mean over observed channels only as its reference. Each observed channel was centered by its own temporal mean after this reference subtraction and scaled by its population standard deviation plus $10^{-6}$ V. Missing-channel means were set to zero and their scales to the median of these observed-channel scales. This fixed convention estimates unavailable amplitude from available electrodes; it neither recovers nor uses the true missing-channel mean or scale. Missing normalized tokens remained zero with their external dropout mask. Inverse transformation used these observed-only statistics and restored the observed-only reference offset; no hidden-target statistics were used. Partial-channel segment masks and segments with fewer than two observed channels were rejected.

We resampled model outputs to the evaluation rate (250 Hz for BCI and 128 Hz for PhysioNet), segmented them at the original trial boundaries, and restored the observed samples before calculating the metrics. Seam correction was disabled. Fixed-seed checks using the actual loader and GPU reconstructor gave identical outputs when hidden targets were replaced by zeros, random values, or nonfinite values in both datasets and both missing-channel conditions. BCI used inference seeds 333, 444, and 555; the coordinate sensitivity and PhysioNet used seed 333. Exact software versions, checksums, and the post-discovery correction plan accompany the corrected results.

The BCI coordinate sensitivity used an isotropic montage scale factor of 0.847755 to avoid coordinate clipping; signals, masks, weights, and sampling were unchanged. The main comparison retained the released coordinate handling.

\subsection{Artifact Stratification}

BCI Competition IV Dataset 2a event code 1023 identifies trials marked for rejection by the original expert annotation. The primary analysis measured reconstruction agreement with fully observed targets, including marked and unmarked trials. Sensitivity analyses repeated the comparison within each stratum. Participants remained the units of aggregation and comparison, with only participants contributing trials to a stratum included in its summary. Both stratified and unstratified corrected ZUNA analyses used three inference seeds. These analyses assess reconstruction of the recorded target, not removal of artifacts from that target.

\subsection{Covariance-Distance Definitions}
\label{sup:covariance}

For covariance-error evaluation, let $A$ and $B$ be the separately estimated, trace-normalized covariance matrices of a reconstructed trial and its fully observed target. The three distances were
\begin{align}
d_{\mathrm{F}}(A,B)&=\lVert A-B\rVert_{\mathrm{F}},\label{eq:s-frob}\\
d_{\mathrm{LE}}(A,B)&=\lVert\log A-\log B\rVert_{\mathrm{F}},\label{eq:s-log}\\
d_{\mathrm{AI}}(A,B)&=\left\lVert\log\!\left(B^{-1/2}AB^{-1/2}\right)\right\rVert_{\mathrm{F}},\label{eq:s-airm}
\end{align}
where $\lVert\cdot\rVert_{\mathrm{F}}$ is the Frobenius norm, $\log$ is the matrix logarithm, and $B^{-1/2}$ is the inverse matrix square root. OAS and Ledoit--Wolf shrinkage were applied before trace normalization. Changing the distance changed the evaluation metric, not the reconstructed signal. These 1--40-Hz covariance-error calculations were separate from the classifier's 8--30-Hz OAS pipeline, which did not trace-normalize its covariance matrices before tangent-space projection.

\subsection{Reference Definitions}
\label{sup:reference}

The reference analysis asked whether a reconstruction could be assessed without access to its fully observed target, using a covariance centroid estimated from separate reference trials. Let $K(c)$ and $K(r)$ be the trace-normalized covariances of the corrupted and reconstructed signals, and let $R_d$ be the reference centroid for distance $d$. Reference movement was
\begin{equation}
\Delta_{\mathrm{ref}}=d\!\left(K(c),R_d\right)-d\!\left(K(r),R_d\right).
\label{eq:s-reference}
\end{equation}
A positive value means that reconstruction brought the covariance closer to the reference; it does not by itself demonstrate greater agreement with the trial's true covariance.

The 16 definitions combined two calibration policies (all reference trials or artifact-unmarked reference trials), four groupings (pooled, participant, class, or participant--class), and two geometries (Frobenius or log-Euclidean): $2\times4\times2=16$. Pooled references combined the eligible reference trials; the other groupings formed separate centroids by participant, class, or participant--class pair. Class-grouped definitions used the corresponding class information. Frobenius centroids used the arithmetic mean; log-Euclidean centroids used the log-Euclidean mean, normalized to unit trace. Only the separately assigned reference trials contributed to centroid estimation.

For validation, reference movement was compared with target-covariance recovery using the fully observed targets. A definition qualified as a general target-free proxy only if its participant-mean Spearman correlation was at least 0.80 and its agreement on the top-ranked method was at least 0.75 in at least five of six missingness conditions. The six conditions are defined in the following subsection. This joint criterion tested whether the proxy remained informative across missingness mechanisms rather than in a single favorable condition.

\subsection{Additional Missingness Conditions}

A separate analysis evaluated BCI targets under six missingness conditions: random-point deletion of 30\% or 50\% of samples, contiguous temporal blocks of 0.5 or 1.0 s, and complete deletion of three or six channels. The comparator set matched the missingness mechanism. Random-point conditions used linear and cubic interpolation; temporal-block conditions used linear interpolation and a piecewise cubic Hermite interpolating polynomial (PCHIP) sensitivity; complete-channel conditions used spherical-spline interpolation. Trial-level metrics and learned-model seeds were averaged within participant before ranking. Negative missing-region mean absolute error (MAE), negative target-covariance error, and positive reference movement were used so that higher values consistently denoted the preferred reconstruction. Spearman correlation measured agreement between method rankings, top-method agreement measured how often rankings selected the same method, and pairwise switch rate measured how often two metrics reversed the order of a method pair. These results were analyzed separately from the main cross-session missing-channel comparison.

\subsection{Error-Conditioned Analysis and Planned FBCSP Analysis}

The error-conditioned analysis tested whether covariance-error differences remained when signal-reconstruction error was similar. Learned-method and classical-method trials were matched on log MAE within participant, missingness condition, and class, using a caliper of 0.25 pooled standard deviations. A complementary residualized analysis modeled classical-method covariance error from log MAE and fixed participant, condition, and class terms. The joint criterion required positive matched and residualized learned-minus-classical effects against both temporal baselines, BH-adjusted $q<0.05$, participant match coverage of at least 80\%, and MAE-distribution support overlap of at least 50\%. No model--comparator pair met all criteria; the results are therefore descriptive rather than evidence of an effect independent of signal error.

The planned BCI classifier used filter-bank common spatial patterns with linear discriminant analysis (FBCSP-LDA): seven 4-Hz bands from 4 to 32 Hz, two common spatial pattern (CSP) components per class, SelectKBest($k=40$), and linear discriminant analysis. Before evaluating reconstructions, its balanced accuracy on fully observed trials had to reach at least 65\% within participant and 50\% under LOSO evaluation. These requirements checked whether the evaluator extracted sufficient task information from fully observed signals. The achieved accuracies were 47.57\% and 33.56\%, respectively, so reconstructed trials were not scored with this classifier.

We audited the event anchors, cue labels, epoch boundaries, channel order, filter-bank outputs, CSP filters, selected features, and participant/session splits. The audit reproduced both fixed-split accuracies exactly. As an implementation positive control, the same feature pipeline was evaluated by stratified five-fold cross-validation using all 288 fully observed Session-T trials per participant, with the same bands, feature count, classifier, and regularization. Mean balanced accuracy was 67.44\% (participant-bootstrap 95\% confidence interval (CI) 57.06--77.84\%), and all nine participant values exceeded four-class chance. This positive control established that the implementation extracted task information and remained separate from the fixed-split reconstruction comparison.

\subsection{Secondary Riemannian BCI Analysis}

Because the planned FBCSP-LDA evaluator did not meet its fully observed-data criteria, a separate covariance-based classifier was specified using fully observed data. In BCI, each participant supplied all 288 Session-T trials for fitting and all 288 Session-E trials for evaluation. A fourth-order zero-phase Butterworth filter restricted signals to 8--30 Hz. The pipeline then applied OAS covariance estimation, Riemannian tangent-space projection, and multinomial logistic regression with $C=1$, the limited-memory Broyden--Fletcher--Goldfarb--Shanno (L-BFGS) solver, and at most 2,000 iterations. Unlike the reconstruction-error pipeline, it did not include trace normalization. The BCI plan required 65\% mean four-class balanced accuracy before reconstructed-trial scoring as a study-specific check of performance above 25\% chance. This check was neither a literature-derived benchmark nor an inferential threshold and did not enter method selection or testing.

The fitted classifier remained fixed while reconstructed trials were evaluated. The analysis included Session-E reconstructions from spherical-spline interpolation, three complete-channel-trained seeds of each study-trained model, and three pretrained ZUNA inference seeds. Metrics were calculated within participant and seed, then averaged over seeds within participant. Balanced accuracy was the unweighted mean recall across classes. For $N$ evaluation trials, let $y_i$ be the true label, $\hat y_i^{(x)}$ the prediction from the fully observed signal, and $\hat y_i^{(r)}$ the prediction after reconstruction. Prediction-change rate and correct-prediction loss rate were
\begin{align}
P_{\mathrm{change}}&=\frac{1}{N}\sum_{i=1}^{N}\mathbf{1}\!\left[\hat y_i^{(r)}\ne\hat y_i^{(x)}\right],\\
P_{\mathrm{loss}}&=\frac{1}{N}\sum_{i=1}^{N}\mathbf{1}\!\left[\hat y_i^{(x)}=y_i,\ \hat y_i^{(r)}\ne y_i\right],
\end{align}
where $\mathbf{1}[\cdot]$ is the indicator function. Both denominators include all evaluation trials. Thus, prediction-change rate is not an error rate, and correct-prediction loss is not conditional on the initially correct trials. In the four-class BCI task, prediction changes can also occur between two incorrect labels.

Model-versus-spherical-spline tests were BH corrected within each outcome across four models and two missing-channel levels (eight tests). Participant bootstrap, participant-by-seed bootstrap, and two-sided Wilcoxon procedures matched the primary reconstruction analysis. The classifier specification and fully observed-data check were recorded on August 16, 2026, before the initial reconstructed-trial scoring. Because this specification followed the reconstruction comparison, the classifier analysis remains secondary.

PhysioNet used the same OAS tangent-space representation and logistic-regression settings for its binary task. For each of the 30 participants excluded from study-trained reconstruction-model fitting, fully observed runs 4 and 8 trained a participant-specific classifier and run 12 evaluated it. This yielded 447 run-12 evaluation trials, rather than the 1,341 trials used for reconstruction evaluation across runs 4, 8, and 12. The separately specified PhysioNet check required the participant-bootstrap 95\% CI for mean fully observed run-12 balanced accuracy to lie above binary chance (0.5). The BCI and PhysioNet checks served similar interpretability purposes but were not equivalent performance thresholds. The classifier then remained fixed while run-12 reconstructions were evaluated.

For the initial analysis, the PhysioNet downstream plan was fixed after the reconstruction comparisons but before its classifier and selection outcomes were inspected. That analysis was initiated only after the preceding BCI participant-held-out analysis met its predefined continuation criterion. This historical sequence does not make the later ZUNA correction a preregistered experiment; the corrected results are reported regardless of direction or significance.

\subsection{Participant-Held-Out Selection of the Reconstruction Method}

Each BCI outer fold excluded one participant from study-trained reconstruction-model fitting, normalization-statistic estimation, covariance-reference estimation, and method selection. The fold-specific DDPM-HDC, MCFM-HDC, and SAITS checkpoints reconstructed Session E from both the other eight participants and the excluded participant. Spherical-spline interpolation required no fitting, and corrected frozen ZUNA outputs were reused. At each missing-channel level, seeds were averaged within participant, then the eight selection participants' mean MAE, OAS Frobenius error, or prediction-change rate determined the selected method. Each criterion-specific choice was evaluated in the ninth participant. The classifier for that participant still used their fully observed Session-T calibration data. Thus, participant holdout applied to reconstruction fitting and method selection, not to all participant-specific calibration.

PhysioNet used the analogous 29-to-one procedure, with 447 run-12 trials across the 30 participants. All 30 evaluated participants had already been excluded from DDPM-HDC, MCFM-HDC, and SAITS fitting and reference construction. In each outer fold, 29 participants selected a method from run-12 MAE, OAS Frobenius error, or prediction-change rate, separately for eight- and 16-channel removal, and the selected method was evaluated on run 12 in the remaining participant. Using the same run for all three selection criteria avoided differences in trial composition. As documented in Section~\ref{sec:models}, the earlier ZUNA report evaluated the same 109-participant BCI2000 corpus; the split here is a new participant holdout under the present protocol, not a dataset previously unseen in ZUNA's published evaluation.

For prediction-change rate and correct-prediction loss rate, each paired contrast was the outcome under MAE- or Frobenius-based selection minus that under prediction-change-based selection. Balanced-accuracy loss used the reverse subtraction. Positive values therefore indicated worse performance under the alternative selection criterion. An exploratory decomposition additionally counted trials whose fully observed prediction was wrong but became correct after reconstruction; positive differences in this outcome indicated additional corrections. These transition rates used all evaluation trials as the denominator. They should not be equated with balanced-accuracy differences, which weight class-specific recall equally.

Each outcome produced one paired value per outer participant. The 10,000-replicate participant-bootstrap intervals and Wilcoxon/BH analyses held the realized reconstruction fits and selected methods fixed. They therefore omitted fitting and selection uncertainty and did not model dependence from overlapping selection and training cohorts. The nominal intervals and adjusted $q$ values describe conditional fold contrasts rather than calibrated generalization inference. This qualification applies to Tables~\ref{tab:s13}--\ref{tab:s17} and the selection panels in Fig.~\ref{fig:s10} and Fig.~\ref{fig:downstream}. Tables~\ref{tab:selection-summary} and~\ref{tab:selection-effects} separate method choices from their held-out outcome differences. Each outcome and dataset had a four-test family comprising two selection contrasts at two missing-channel levels.

One sensitivity analysis removed ZUNA from the candidate set before repeating selection. Another examined the influence of participants with weak fully observed classification performance: it retained the 24 PhysioNet participants whose run-12 balanced accuracy exceeded 0.5 and repeated selection in 24 outer folds, using the other 23 eligible participants in each fold. Selection and evaluation were both restricted to this subset; the original selections were not simply reused.

\subsection{Exploratory Selection Diagnostics}

After inspecting the corrected results, we calculated the selection margin as the gap between the lowest and second-lowest mean prediction-change rates in each selection cohort. The excluded participant contributed no data to this margin. BCI used fold-specific reconstruction outputs after seed averaging within participant; the fixed comparators retained their existing outputs. PhysioNet used its fixed participant-level outputs. We then ranked the selected method among all five candidates in the excluded participant, with a lower prediction-change rate receiving a better rank. Rates were rounded to 12 decimal places to preserve numerical ties, and tied methods received their shared minimum rank. Diagnostic source tables provide each fold's margin, rank, and tie range. These exploratory summaries describe the observed choices; they introduced no new significance tests or selection rules.

\subsection{Condition-Specific Analysis}

Fig.~\ref{fig:s3} summarizes a separate 864-trial analysis. Its missingness-compatible method sets included temporal linear and spline interpolation, conditional score-based diffusion imputation (CSDI), DDPM-HDC, MCFM-HDC, and SAITS as applicable to each condition. CSDI was used only in this condition-specific analysis.

\subsection{Optimization and Conditioning Diagnostics}

Epoch-level training losses were retained for all 18 cross-session BCI model fits. Curves are shown by seed and as a seed mean after normalization to epoch-0 loss (Fig.~\ref{fig:s5}). The final epoch was used for every fit. The retained records characterize training behavior through the final-epoch checkpoint.

To assess numerical stability, OAS and Ledoit--Wolf covariances were recomputed from stored BCI reconstructions. For each covariance, we calculated the minimum eigenvalue, the maximum-to-minimum eigenvalue ratio (condition number), whether that ratio was finite, and the numerical rank. Numerical rank counted eigenvalues above $10^{-10}$ times the maximum eigenvalue; matrix-logarithm and inverse-square-root calculations used an eigenvalue floor of $10^{-12}$. Study-trained-model values were averaged across three training seeds within trial before calculating descriptive quartiles. ZUNA conditioning used corrected inference seed 333. All trials entered these summaries. Table~\ref{tab:s8} reports OAS values; the source data provide the corresponding Ledoit--Wolf diagnostics.

\section{Additional Results}
\label{app:results}

\subsection{Frobenius Contrasts Across Artifact Strata}

\begin{figure}[!htbp]
\centering
\includegraphics[width=\textwidth]{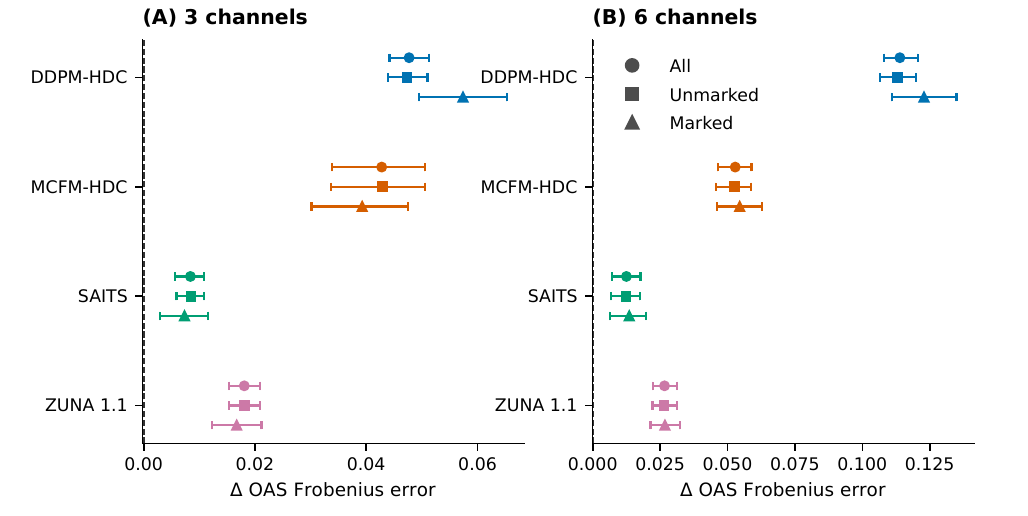}
\caption{Artifact-stratified sensitivity. (A) Learned-method minus spherical-spline OAS Frobenius covariance error with three missing channels. (B) The corresponding difference with six missing channels. Each panel reports all, unmarked, and expert-marked BCI target trials; positive values favor spherical-spline interpolation. Points and bars show participant-level means and 95\% participant-bootstrap CIs within each stratum. Models trained in this study average three training seeds; corrected ZUNA averages three inference seeds in every stratum.}
\label{fig:s1}
\end{figure}

The cross-session, unmarked-only, and marked-only BCI analyses produced the same sign for the principal OAS Frobenius contrasts (Fig.~\ref{fig:s1}). Marked strata produced wider intervals because event 1023 was sparse and participant counts varied by stratum. The cross-session pattern was therefore stable across expert-marked and unmarked targets. The analysis addressed reconstruction against fully observed targets; artifact removal and denoising define a separate task.

\FloatBarrier
\subsection{Reference Movement Across Conditions}

\begin{figure}[!htbp]
\centering
\includegraphics[width=0.96\textwidth]{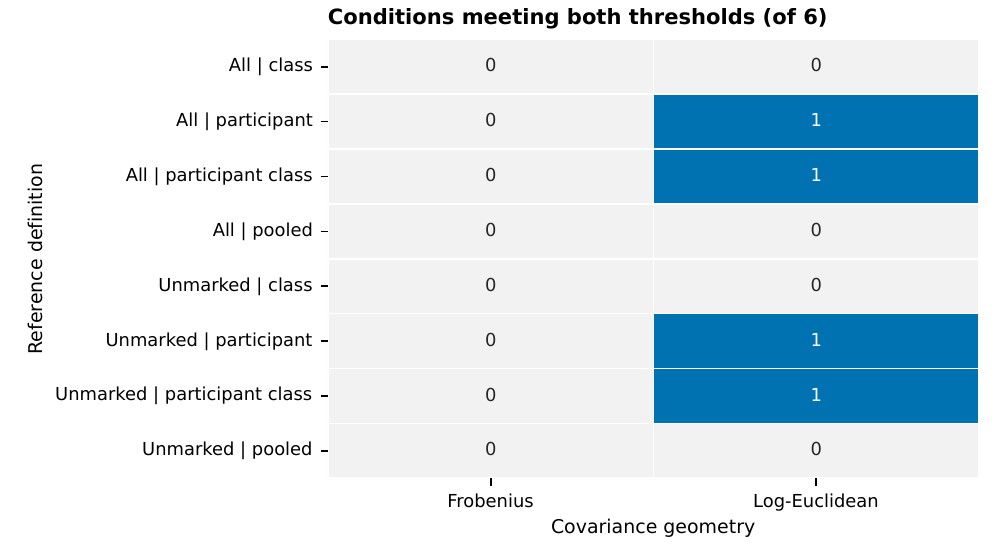}
\caption{Reference-proxy analysis. Number of the six missingness conditions in which each calibration policy, reference grouping, and covariance geometry achieved participant-mean Spearman correlation of at least 0.80 with target-covariance recovery and top-method agreement of at least 0.75. At least five conditions were required for use as a general recovery proxy; the highest count was one.}
\label{fig:s2}
\end{figure}

None of the 16 reference definitions met the requirement of satisfying both proxy criteria in at least five of six missingness conditions (Fig.~\ref{fig:s2}). Frobenius definitions satisfied the joint criterion in none of the six conditions, whereas four log-Euclidean definitions satisfied the joint criterion in one condition each. Thus, proximity to a calibration reference was at most a condition-specific descriptor, rather than a general substitute for target-covariance recovery.

\FloatBarrier
\subsection{Metric Concordance Across Missingness Conditions}

\begin{figure}[!htbp]
\centering
\includegraphics[width=\textwidth]{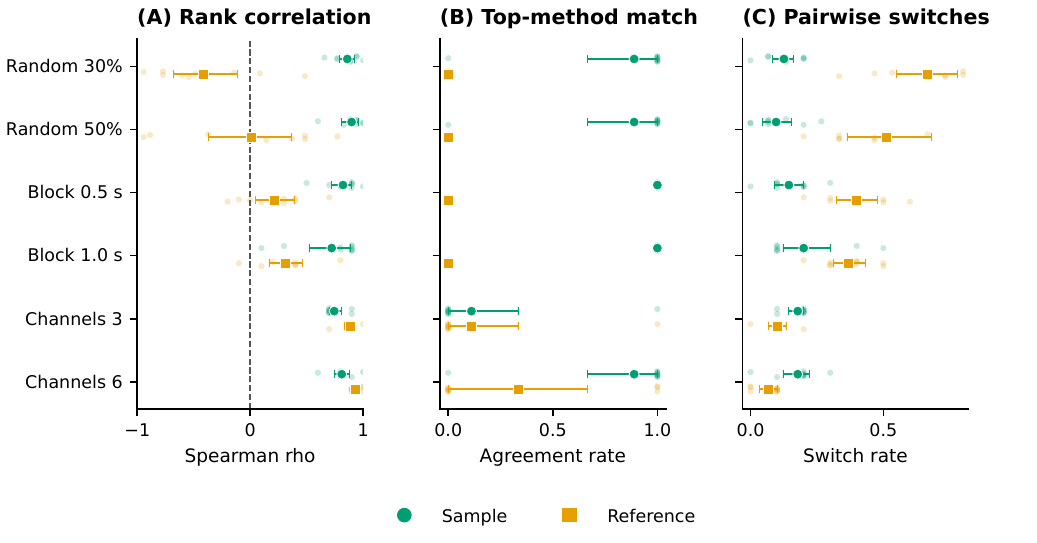}
\caption{Condition-specific metric concordance. (A) Spearman rank correlation between signal-reconstruction ranking and each covariance-based ranking. (B) Fraction of comparisons in which the two rankings selected the same top method. (C) Fraction of pairwise method comparisons whose order changed between rankings. Sample denotes target-covariance quality; reference denotes calibration-reference movement. Results are shown within missingness-compatible method sets for a separate set of 864 evaluated trials.}
\label{fig:s3}
\end{figure}

Signal-reconstruction quality and Frobenius covariance quality had positively correlated method rankings within each missingness condition, but the top-ranked method still differed in some comparisons (Fig.~\ref{fig:s3}). Reference-movement rankings were negatively aligned with signal-reconstruction rankings under 30\% random-point deletion and strongly positively aligned under complete-channel deletion. Therefore, correlation between metrics did not guarantee agreement on which reconstruction method to select.

\FloatBarrier
\subsection{Error-Conditioned and Planned FBCSP Results}

\begin{figure}[!htbp]
\centering
\includegraphics[width=\textwidth]{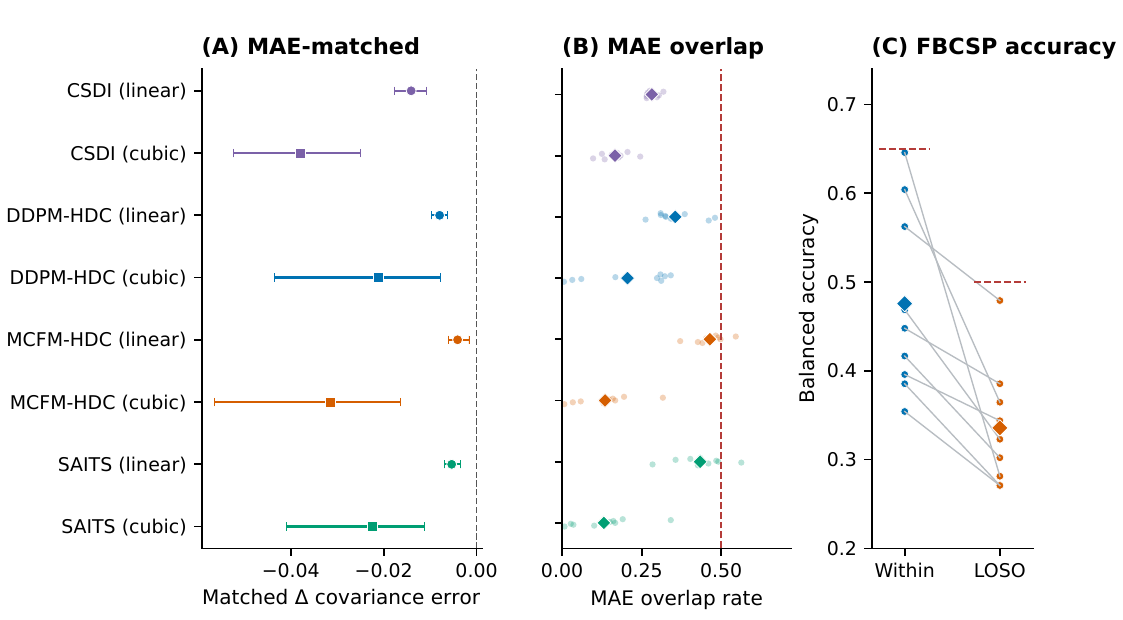}
\caption{Error-conditioned and planned FBCSP analyses. (A) Covariance-structure error differences after matching each learned method to linear or cubic interpolation on missing-region MAE. (B) Overlap of the corresponding MAE distributions; the dashed line marks the required overlap threshold. (C) Balanced accuracy of the planned FBCSP classifier in within-participant and LOSO evaluation on fully observed trials. An implementation audit reproduced these fixed-split results; the separate all-Session-T positive control is reported in the text and source data. FBCSP evaluation ended at the fully observed stage.}
\label{fig:s4}
\end{figure}

Error-conditioned effects fell outside the joint criteria for independence from missing-region error (Fig.~\ref{fig:s4}). The planned FBCSP evaluator reached 47.57\% within-participant and 33.56\% LOSO balanced accuracy on fully observed data, so its evaluation ended at that stage. A line-by-line audit reproduced the fixed-split results. The untuned all-Session-T cross-validation positive control reached 67.44\% mean balanced accuracy and exceeded chance in all nine participants. This positive control showed that the implementation extracted task information under all-Session-T cross-validation; it did not establish why the fixed-split accuracies were lower. The later OAS tangent-space analysis in the main text used a separately specified evaluator.

\FloatBarrier
\subsection{Reconstruction-Method Choices in Held-Out Selection}

Missing-channel MAE selected SAITS in every BCI outer fold, and OAS Frobenius error selected spherical-spline interpolation in every fold (Table~\ref{tab:s13}). Prediction-change rate selected DDPM-HDC in all nine folds after three-channel removal and DDPM-HDC in four folds and MCFM-HDC in five after six-channel removal. In the participant excluded from study-trained reconstruction-model fitting and method selection, MAE-based selection increased prediction-change rate by 7.9 and 7.0 percentage points relative to prediction-change-based selection ($q=0.0260$ and $0.0273$). The corresponding Frobenius-selection differences were 8.8 and 7.8 points ($q=0.0156$ and $0.0234$). All four nominal prediction-change $q$ values were below 0.05 in the conditional paired analysis. Because the folds overlap, these nominal tests do not provide calibrated evidence of generalization beyond the realized fold contrasts. Prediction-change selection yielded higher balanced accuracy on average, with all four nominal $q$ values above 0.05. Correct-prediction loss rate increased by 5.5 and 3.8 points under MAE selection and by 5.1 and 4.5 points under Frobenius selection. All four bootstrap intervals excluded zero, but only the two three-channel tests had $q<0.05$ ($q=0.0391$ each; six-channel $q=0.0990$ and $0.1289$).

\FloatBarrier
\subsection{Training Histories Across Seeds and Mask Regimes}

\begin{figure}[!htbp]
\centering
\includegraphics[width=\textwidth]{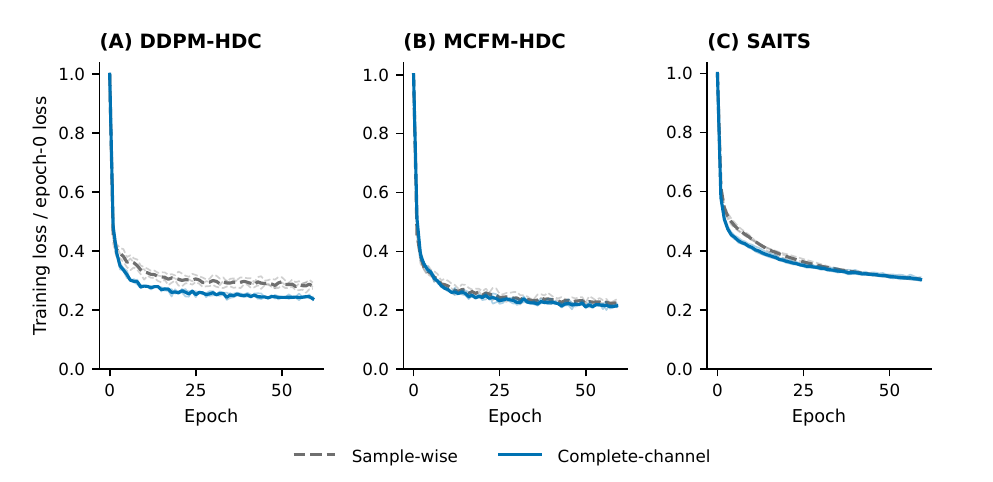}
\caption{BCI training histories. (A) DDPM-HDC training objective normalized by epoch-0 loss. (B) MCFM-HDC normalized training objective. (C) SAITS normalized training objective. Thin lines show the three model-training seeds; thick lines show seed means. Losses from sample-wise and complete-channel masking are interpreted within model because their missingness distributions differ. Every fit used the final epoch.}
\label{fig:s5}
\end{figure}

All 18 training histories decreased from their epoch-0 values (Fig.~\ref{fig:s5}). Final losses were 21.0--31.1\% of initial loss. Last-10-epoch raw-loss slopes ranged from $-9.0\times10^{-4}$ to $3.2\times10^{-4}$; the positive final slope occurred for one complete-channel-trained DDPM-HDC seed, whose final loss (0.1766) remained close to its minimum (0.1684 at epoch 55). The training objectives remained stable through the retained final-epoch checkpoints. The retained histories contain training losses.

\FloatBarrier
\subsection{Model- and Metric-Specific PhysioNet Results}

\begin{figure}[!htbp]
\centering
\includegraphics[width=\textwidth]{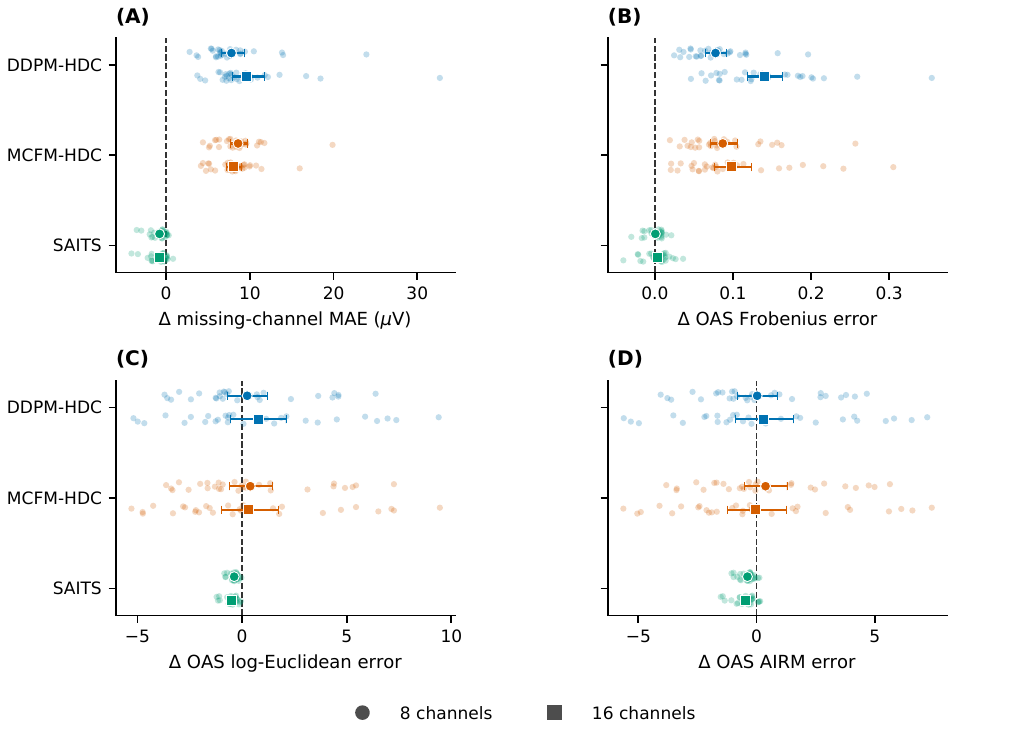}
\caption{PhysioNet cross-dataset evaluation across reconstruction metrics. (A) Complete-channel-trained model minus spherical-spline interpolation for missing-channel MAE. (B) The corresponding difference in OAS Frobenius target-covariance error. (C) The corresponding difference in OAS log-Euclidean target-covariance error. (D) The corresponding difference in OAS affine-invariant Riemannian target-covariance error. Positive values favor spherical-spline interpolation; negative values favor the learned model. Small points show participant means after averaging three training seeds; large markers show means; bars show participant-by-seed bootstrap 95\% CIs. Circles denote eight missing channels; squares denote 16 missing channels.}
\label{fig:s6}
\end{figure}

PhysioNet showed positive DDPM-HDC and MCFM-HDC learned-minus-spherical MAE and OAS Frobenius contrasts, while their log-Euclidean and affine-invariant Riemannian metric (AIRM) contrasts were heterogeneous and had participant-by-seed bootstrap 95\% CIs spanning zero (Fig.~\ref{fig:s6}). SAITS reduced missing-channel MAE and Riemannian covariance error relative to spherical-spline interpolation; its Frobenius CIs spanned zero. The cross-dataset results were therefore model and metric specific.

\FloatBarrier
\subsection{Error Measures Under Persistent Channel Loss}

\begin{figure}[!htbp]
\centering
\includegraphics[width=\textwidth]{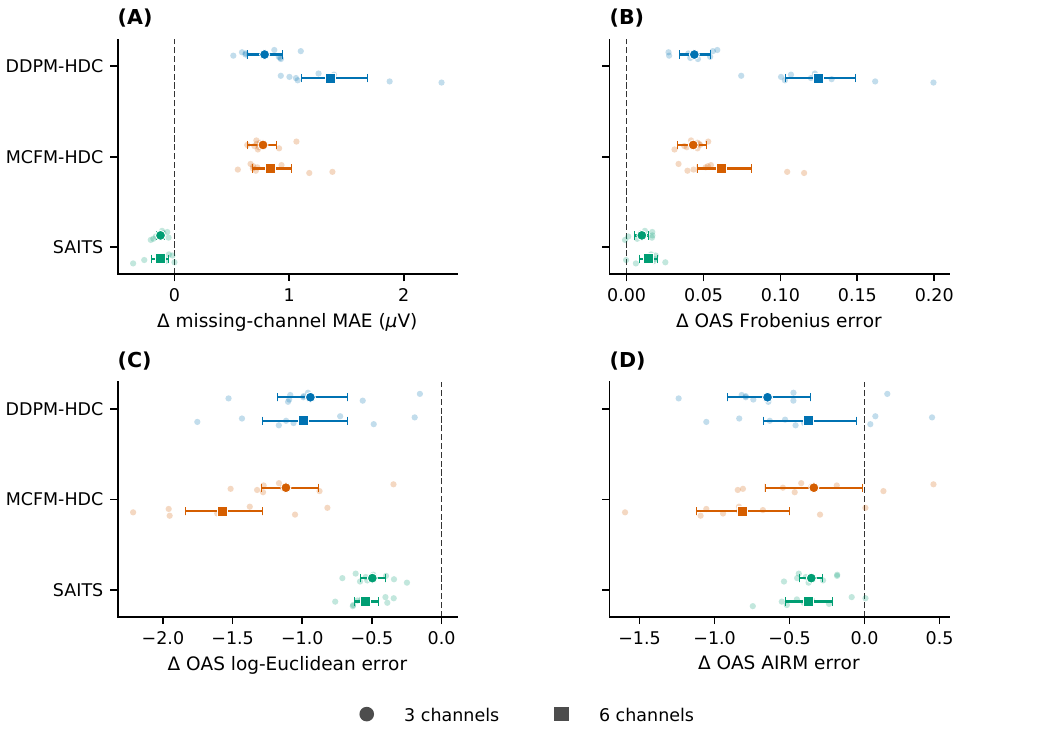}
\caption{Persistent session-level missing-channel sensitivity. (A) Complete-channel-trained model minus spherical-spline interpolation for missing-channel MAE. (B) The corresponding difference in OAS Frobenius target-covariance error. (C) The corresponding difference in OAS log-Euclidean target-covariance error. (D) The corresponding difference in OAS affine-invariant Riemannian target-covariance error. One channel subset remained missing across all Session-E trials of a participant, with three deterministic pattern replicates per participant and missing-channel level. Positive values favor spherical-spline interpolation; negative values favor the learned model. Small points show participant means after pattern and seed averaging; large markers show means; bars show participant-by-seed bootstrap 95\% CIs.}
\label{fig:s7}
\end{figure}

The session-level analysis retained the main metric pattern (Fig.~\ref{fig:s7}). DDPM-HDC and MCFM-HDC had higher missing-channel MAE and OAS Frobenius error than spherical-spline interpolation with three and six missing channels. SAITS had lower MAE but higher Frobenius error. Every OAS log-Euclidean contrast was negative, favoring learned reconstruction; AIRM effects were also negative on average. Values for each participant and seed, participant-by-seed bootstrap intervals, and adjusted tests are supplied with the source data.

\FloatBarrier
\subsection{ZUNA Inference-Seed and Dataset Sensitivities}

\begin{figure}[!htbp]
\centering
\includegraphics[width=\textwidth]{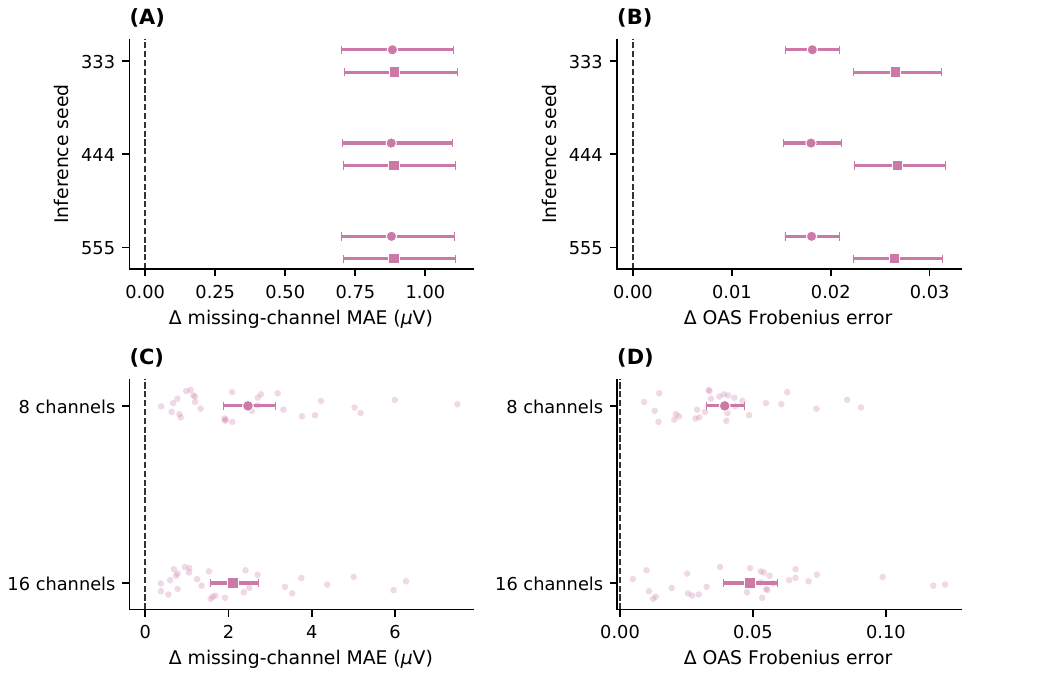}
\caption{ZUNA sampling and external-dataset analyses. (A) Seed-specific BCI ZUNA-minus-spherical differences in missing-channel MAE. (B) Seed-specific BCI differences in OAS Frobenius covariance error. Circles and squares in (A) and (B) denote three and six missing BCI channels. (C) PhysioNet participant-level differences in missing-channel MAE. (D) PhysioNet participant-level differences in OAS Frobenius covariance error. Positive values favor spherical-spline interpolation; negative values favor ZUNA. BCI used three inference seeds. PhysioNet used one seed and 30 participants held out from all study-trained-model fitting and reference construction.}
\label{fig:s8}
\end{figure}

The three corrected BCI ZUNA inference seeds produced similar learned-minus-spherical effects (Fig.~\ref{fig:s8}). Seed-specific differences in balanced accuracy ranged from $-1.6$ to $-1.3$ percentage points with three missing channels and 0.8--1.7 points with six missing channels. BCI signal-reconstruction and OAS Frobenius errors remained higher than spherical-spline interpolation for every seed. Seed-averaged OAS log-Euclidean contrasts had CIs spanning zero; OAS AIRM contrasts were positive with CIs excluding zero, but their BH-adjusted tests did not reach $q<0.05$ ($q=0.0729$ at both levels). On PhysioNet, MAE and OAS Frobenius errors were higher under ZUNA at both levels, while OAS log-Euclidean errors were lower. The OAS AIRM contrast had a CI spanning zero at eight channels and favored ZUNA at 16 channels ($q=0.0431$; Table~\ref{tab:s11}). Under the observed-only correction, the ZUNA comparison was dataset- and geometry-dependent.

The clamp-free coordinate sensitivity lowered every evaluated ZUNA error on average relative to the published coordinate handling, although not in every participant (Table~\ref{tab:s12}). The change was small for MAE and Frobenius covariance error. Clamp-free ZUNA remained worse than spherical-spline interpolation for MAE and OAS Frobenius error in all nine participants. Its OAS log-Euclidean CIs spanned zero, and AIRM differences remained positive with CIs excluding zero but $q=0.0848$ at both levels. Both coordinate conditions used the observed-only correction and seed 333; this sensitivity isolates coordinate scaling, with released coordinate handling retained for the main comparator.

\FloatBarrier
\subsection{Classifier Performance Across Reconstruction Methods}

\begin{figure}[!htbp]
\centering
\includegraphics[width=\textwidth]{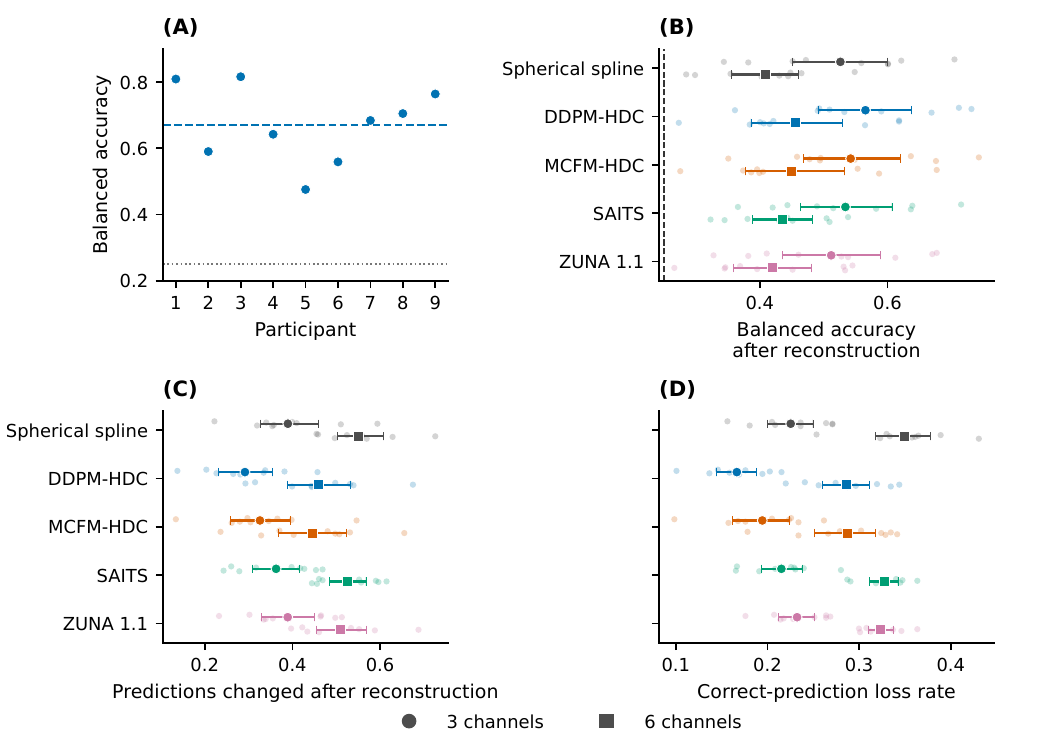}
\caption{Classifier performance across reconstruction methods. (A) Balanced accuracy on fully observed Session-E trials for participant-specific classifiers trained on fully observed Session-T trials; the dashed blue line marks the participant mean and the dotted gray line marks four-class chance. (B) Balanced accuracy after reconstruction. (C) Fraction of predictions that changed relative to fully observed trials. (D) Fraction of all trials whose fully observed prediction was correct but whose reconstructed prediction was wrong. Small points show participant means after averaging model-training or inference seeds; large markers show means; bars show participant-by-seed bootstrap 95\% CIs. Circles denote three missing channels; squares denote six missing channels.}
\label{fig:s9}
\end{figure}

The OAS tangent-space classifier reached 67.2\% mean balanced accuracy on fully observed Session-E trials, with substantial participant heterogeneity (Fig.~\ref{fig:s9}(A)). Reconstruction reduced balanced accuracy for every method on average. DDPM-HDC had the highest mean reconstructed balanced accuracy at both levels, whereas DDPM-HDC and MCFM-HDC produced the lowest mean prediction-change rates after three- and six-channel removal, respectively (Fig.~\ref{fig:s9}(B),(C)). DDPM-HDC also produced the lowest mean correct-prediction loss rates (Fig.~\ref{fig:s9}(D)). All model-versus-spherical balanced-accuracy and correct-prediction-loss contrasts had BH-adjusted $q>0.05$. Prediction-change contrasts favored DDPM-HDC at both levels and MCFM-HDC at six channels with $q=0.0313$; neither ZUNA contrast had $q<0.05$. The participant-held-out method-selection analysis in the main paper therefore treats prediction preservation and classification accuracy as distinct outcomes.

\FloatBarrier
\subsection{PhysioNet Participant-Holdout Results}

\begin{figure}[!htbp]
\centering
\includegraphics[width=\textwidth]{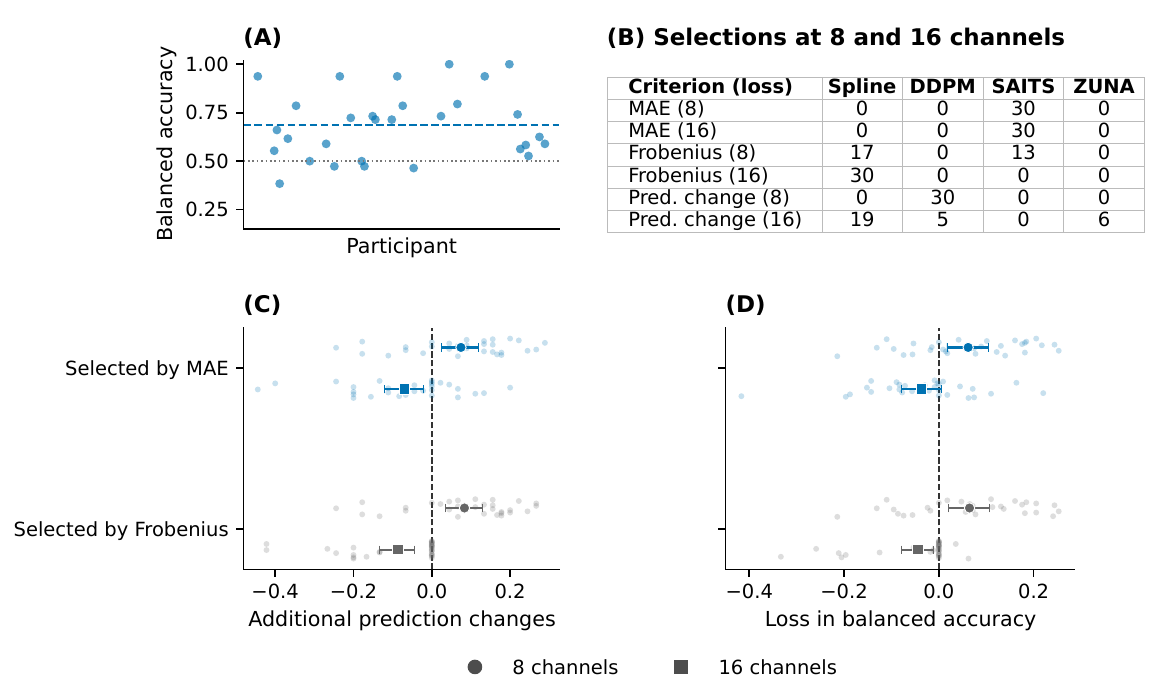}
\caption{PhysioNet participant-held-out method selection. (A) Balanced accuracy on fully observed run-12 trials for participant-specific classifiers trained on fully observed runs 4 and 8; the dashed line marks the participant mean and the dotted line marks binary chance. (B) Table of selected-model fold counts for each criterion, separately for eight and 16 missing channels; columns are Spline, DDPM, SAITS, and ZUNA. (C) Additional prediction changes when selection used MAE or Frobenius error instead of prediction-change rate. (D) Loss in balanced accuracy under the same comparison. Positive values in (C) and (D) indicate worse performance than prediction-change selection; negative prediction-change differences at 16 channels show the reversed held-out direction. Small points show outer participants; large markers show participant means; bars show 95\% participant-bootstrap intervals of the realized contrasts. These intervals omit fitting and selection uncertainty and do not model fold dependence. Circles denote eight missing channels; squares denote 16 missing channels. All 30 participants were excluded from study-trained reconstruction-model fitting and covariance-reference estimation.}
\label{fig:s10}
\end{figure}

Fig.~\ref{fig:downstream}(B),(D) presents the PhysioNet prediction-change and correct-prediction-loss contrasts alongside BCI. Fig.~\ref{fig:s10} adds the fully observed classifier check, fold-choice counts, and balanced-accuracy contrasts.

The PhysioNet classifier reached 68.58\% mean balanced accuracy on fully observed run-12 trials (participant-bootstrap 95\% CI 62.44--74.86\%), and 24 of 30 participant values exceeded 0.5 (Fig.~\ref{fig:s10}(A)). MAE selected SAITS in all 30 outer folds. Prediction-change rate selected DDPM-HDC in all folds at eight channels, but spherical splines in 19, ZUNA in six, and DDPM-HDC in five folds at 16 channels (Fig.~\ref{fig:s10}(B)). MAE selection increased held-out prediction-change rate by 7.4 percentage points after eight-channel removal ($q=0.0129$), but reduced it by 6.9 points after 16-channel removal ($q=0.0162$; Fig.~\ref{fig:s10}(C)). Thus the severe-condition result reversed direction: selecting by prediction-change rate in the other participants did not guarantee better prediction preservation in the held-out participant. Balanced-accuracy losses under MAE selection were 6.2 points ($q=0.0266$) and $-3.7$ points ($q=0.0902$), respectively (Fig.~\ref{fig:s10}(D)). Correct-prediction-loss differences were 6.7 and $-5.6$ points ($q=0.0043$ and $0.0126$).

Frobenius selection chose spherical splines in 17 folds and SAITS in 13 at eight channels, and spherical splines in all folds at 16 channels. Its prediction-change differences relative to prediction-change selection were 8.3 and $-8.6$ points ($q=0.0119$ at both levels), so this contrast also reversed direction. Restricting selection and evaluation to the 24 participants whose fully observed balanced accuracy exceeded 0.5 gave MAE-selection prediction-change differences of 6.4 and $-1.4$ points ($q=0.0989$ and $0.8270$). Correct-prediction-loss differences were 6.1 and $-0.7$ points ($q=0.0256$ and $0.7931$; Table~\ref{tab:s15}). The 16-channel sensitivity interval included zero, so the negative mean was attenuated rather than independently confirmed. These results did not establish a consistent prediction-preservation advantage across channel-loss levels or the classifier-quality sensitivity.

\FloatBarrier
\subsection{Near-Tied Candidates and Held-Out Ordering}

Selection-set margins narrowed at higher channel loss (Table~\ref{tab:s18}). The median gap between the two lowest prediction-change rates was 4.398 and 0.362 percentage points in BCI, and 5.613 and 0.345 points in PhysioNet. At three-channel BCI loss, the selected method ranked first in seven of nine excluded participants; at six channels, it ranked first in only one. Under severe PhysioNet loss it had a tie-aware minimum rank of four or five in 20 of 30 participants; four additional participants were tied across ranks three and four.

For severe PhysioNet, cohort-mean prediction-change rates were 28.0\% for spherical-spline interpolation, 28.3\% for ZUNA, and 28.6\% for DDPM-HDC. The fold-selected policy nevertheless averaged 36.6\% in the excluded participants. These post hoc diagnostics are consistent with selection instability among near-tied candidates, not an intrinsic MAE advantage. Cohort means are descriptive, not independent validation of a retrospectively chosen fixed method. The raw floating-point ranking assigned 21 participants to ranks 4--5; one spline--SAITS difference of approximately $6\times10^{-17}$ was a numerical tie, giving the tie-aware count reported here.

\FloatBarrier
\clearpage
\section{Additional Tables}
\label{app:tables}

{\footnotesize\noindent\emph{Note:} Accompanying source CSV files in the reproducibility package retain the \texttt{table\_s1}--\texttt{table\_s18} naming corresponding to Tables~\ref{tab:s1}--\ref{tab:s18}.\par\vspace{4pt}}

\begin{table}[H]
\caption{Complete-Channel Minus Sample-Wise Training: OAS Frobenius Error in BCI}
\label{tab:s1}
\centering
\begin{tabular}{llrrr}
\toprule
Model & Missing channels & Mean difference & \shortstack{Participant-by-seed\\bootstrap 95\% CI} & Interpretation \\
\midrule
DDPM-HDC & 3 & 0.0181 & 0.0150 to 0.0211 & Higher Frobenius error \\
DDPM-HDC & 6 & 0.0284 & 0.0242 to 0.0323 & Higher Frobenius error \\
MCFM-HDC & 3 & $-0.0423$ & $-0.0479$ to $-0.0371$ & Lower Frobenius error \\
MCFM-HDC & 6 & $-0.0247$ & $-0.0311$ to $-0.0190$ & Lower Frobenius error \\
SAITS & 3 & 0.0014 & $-0.0014$ to 0.0038 & CI includes zero \\
SAITS & 6 & $-0.0128$ & $-0.0191$ to $-0.0075$ & Lower Frobenius error \\
\bottomrule
\end{tabular}
\end{table}

\begin{table}[H]
\caption{Learned Minus Spherical OAS Frobenius Error Across Analyses}
\label{tab:s2}
\centering
\footnotesize
\setlength{\tabcolsep}{4pt}
\begin{tabular*}{\textwidth}{@{\extracolsep{\fill}}lllrrr@{}}
\toprule
Analysis & Model & \shortstack{Missing\\channels} & \shortstack{Mean\\difference} & \shortstack{95\% CI or\\interval summary} & \shortstack{Positive\\participants} \\
\midrule
BCI cross-session & DDPM-HDC & 3 & 0.0477 & 0.0442 to 0.0513 & 9/9 \\
BCI cross-session & DDPM-HDC & 6 & 0.1139 & 0.1081 to 0.1205 & 9/9 \\
BCI cross-session & MCFM-HDC & 3 & 0.0428 & 0.0339 to 0.0505 & 9/9 \\
BCI cross-session & MCFM-HDC & 6 & 0.0528 & 0.0463 to 0.0589 & 9/9 \\
BCI cross-session & SAITS & 3 & 0.0084 & 0.0056 to 0.0109 & 9/9 \\
BCI cross-session & SAITS & 6 & 0.0124 & 0.0070 to 0.0177 & 9/9 \\
BCI cross-session & ZUNA 1.1 & 3 & 0.0181 & 0.0153 to 0.0210 & 9/9 \\
BCI cross-session & ZUNA 1.1 & 6 & 0.0266 & 0.0224 to 0.0313 & 9/9 \\
\midrule
BCI LOSO & DDPM-HDC & 3/6 & 0.0471/0.1123 & positive in both conditions & 9/9, 9/9 \\
BCI LOSO & MCFM-HDC & 3/6 & 0.0464/0.0554 & positive in both conditions & 9/9, 9/9 \\
BCI LOSO & SAITS & 3/6 & 0.0069/0.0112 & positive in both conditions & 9/9, 9/9 \\
\midrule
PhysioNet & DDPM-HDC & 8/16 & 0.0777/0.1400 & positive in both conditions & 30/30, 30/30 \\
PhysioNet & MCFM-HDC & 8/16 & 0.0869/0.0987 & positive in both conditions & 30/30, 30/30 \\
PhysioNet & SAITS & 8/16 & 0.0006/0.0037 & CIs include zero & 17/30, 20/30 \\
\bottomrule
\end{tabular*}
\end{table}

\begin{table}[H]
\caption{BCI OAS Covariance-Geometry Contrasts Relative to Spherical-Spline Interpolation}
\label{tab:s3}
\centering
\begin{tabular}{llrrr}
\toprule
Model & Missing channels & Frobenius & Log-Euclidean & AIRM \\
\midrule
DDPM-HDC & 3 & 0.0477 & $-0.9131$ & $-0.6478$ \\
DDPM-HDC & 6 & 0.1139 & $-0.9865$ & $-0.3688$ \\
MCFM-HDC & 3 & 0.0428 & $-1.1299$ & $-0.3470$ \\
MCFM-HDC & 6 & 0.0528 & $-1.5640$ & $-0.8006$ \\
SAITS & 3 & 0.0084 & $-0.4863$ & $-0.3547$ \\
SAITS & 6 & 0.0124 & $-0.5631$ & $-0.3835$ \\
ZUNA 1.1 & 3 & 0.0181 & 0.0688 & 0.3831 \\
ZUNA 1.1 & 6 & 0.0266 & 0.0063 & 0.5049 \\
\bottomrule
\end{tabular}
\par\vspace{6pt}
\noindent\parbox{\textwidth}{\footnotesize Entries are OAS mean-error differences; positive values favor spherical-spline interpolation. Ledoit--Wolf contrasts for the same reconstructions are retained in \path{figure3_participant_seed_units.csv}, in the \texttt{delta\_ledoit\_wolf\_*} columns. ZUNA estimator-specific intervals and tests are in \path{zuna_inference.csv}. The Ledoit--Wolf sensitivity is not displayed as OAS values in this table.}

\end{table}

\begin{table}[H]
\caption{Model Configuration and BCI Training-Loss Summary}
\label{tab:s4}
\setlength{\tabcolsep}{3pt}
\centering
\footnotesize
\begin{tabular*}{\textwidth}{@{\extracolsep{\fill}}lllrrrrl@{}}
\toprule
Model & Training mask & Parameters & Seeds & \shortstack{Initial loss\\range} & \shortstack{Final loss\\range} & \shortstack{Final/initial\\range} & \shortstack{Checkpoint\\rule} \\
\midrule
DDPM-HDC & Sample-wise & 277,206 & 3 & 0.5673--0.6253 & 0.1649--0.1701 & 0.272--0.293 & Epoch 60 \\
DDPM-HDC & Complete-channel & 277,206 & 3 & 0.7102--0.7276 & 0.1659--0.1766 & 0.234--0.245 & Epoch 60 \\
MCFM-HDC & Sample-wise & 277,206 & 3 & 0.3971--0.4264 & 0.0920--0.0941 & 0.216--0.237 & Epoch 60 \\
MCFM-HDC & Complete-channel & 277,206 & 3 & 0.1980--0.2047 & 0.0426--0.0442 & 0.210--0.223 & Epoch 60 \\
SAITS & Sample-wise & 164,496 & 3 & 0.6262--0.6409 & 0.1885--0.1961 & 0.301--0.307 & Epoch 60 \\
SAITS & Complete-channel & 164,496 & 3 & 0.5646--0.5797 & 0.1718--0.1756 & 0.298--0.311 & Epoch 60 \\
ZUNA 1.1 & Pretrained & \rowstack{approximately\\380 M} & \rowstack{BCI 3;\\PhysioNet 1} & -- & -- & -- & No fine-tuning \\
\bottomrule
\end{tabular*}
\par\vspace{6pt}
\noindent\parbox{\textwidth}{\footnotesize Study-trained-model rows describe the 22-channel BCI configurations. For 64-channel PhysioNet input, DDPM-HDC and MCFM-HDC each had 288,000 parameters and SAITS had 198,784. Final/initial ratios describe training loss, not validation performance. Dataset-specific counts and checkpoint checksums are recorded in \path{model_run_provenance.csv}; training-mask and optimizer details are given in Appendix~\ref{sup:training}.}
\end{table}

\begin{table}[H]
\caption{Additional Analyses and Results}
\label{tab:s5}
\centering
\small
\begin{tabular}{L{0.20\textwidth}L{0.27\textwidth}L{0.18\textwidth}L{0.24\textwidth}}
\toprule
Analysis & Criterion & Main result & Interpretation \\
\midrule
Matched training & Same training-mask effect sign at both severities & DDPM-HDC and MCFM-HDC showed the same sign & Mask matching had model-specific effects \\
BCI participant generalization & Participant sign counts, reported descriptively & DDPM-HDC, MCFM-HDC, and SAITS: 9/9 positive at both levels & Positive direction across all LOSO folds \\
PhysioNet participant holdout & Participant sign counts, reported descriptively & DDPM-HDC and MCFM-HDC: 30/30 positive at both levels; SAITS: 17/30 and 20/30 & Model-specific dataset-level pattern \\
Reference proxy & $\rho\geq0.80$ and top-method agreement $\geq0.75$ in at least 5/6 conditions & No definition met the rule (0/16) & Condition-specific descriptor only \\
Planned FBCSP analysis & At least 65\% within participant and 50\% LOSO & 47.57\% / 33.56\%; below criteria & Evaluation ended at fully observed stage \\
FBCSP implementation audit & Untuned all-Session-T five-fold positive control above four-class chance & 67.44\% mean; 9/9 above chance & Confirmed task information in the implementation \\
Riemannian BCI classifier & Study-specific fully observed-data interpretability check (65\% mean balanced accuracy) & 67.2\%; restored trials evaluated & Check did not enter selection or inference \\
PhysioNet Riemannian analysis & Chance-based fully observed-data check for the binary task & 68.6\% (62.4--74.9\%); 95\% CI above chance & Check did not enter selection or inference \\
Error-conditioned covariance effect & Matching, residualization, support overlap, and multiplicity criteria & 0 model--comparator pairs met joint criteria & Reported descriptively \\
\bottomrule
\end{tabular}
\end{table}

\begin{table}[H]
\caption{Absolute BCI Signal-Reconstruction and OAS Frobenius Errors}
\label{tab:s6}
\setlength{\tabcolsep}{1.5pt}
\centering
\footnotesize
\begin{tabular*}{\textwidth}{@{\extracolsep{\fill}}llrrrrr@{}}
\toprule
Model & \shortstack{Missing\\channels} & MAE ($\mu$V) & \shortstack{Root mean squared error\\(RMSE; $\mu$V)} & OAS Frobenius & \shortstack{MAE change\\vs. spherical} & \shortstack{Frobenius change\\vs. spherical} \\
\midrule
Spherical spline & 3 & 1.2845 & 1.7485 & 0.0161 & 0.0\% & 0.0\% \\
Spherical spline & 6 & 1.3557 & 1.8851 & 0.0252 & 0.0\% & 0.0\% \\
DDPM-HDC & 3 & 2.1139 & 2.8599 & 0.0638 & +64.6\% & +295.9\% \\
DDPM-HDC & 6 & 2.6080 & 3.5607 & 0.1391 & +92.4\% & +452.1\% \\
MCFM-HDC & 3 & 2.0401 & 2.6422 & 0.0589 & +58.8\% & +265.3\% \\
MCFM-HDC & 6 & 2.1134 & 2.7806 & 0.0780 & +55.9\% & +209.6\% \\
SAITS & 3 & 1.1213 & 1.5081 & 0.0245 & $-12.7$\% & +52.1\% \\
SAITS & 6 & 1.2225 & 1.6591 & 0.0376 & $-9.8$\% & +49.4\% \\
ZUNA 1.1 & 3 & 2.1646 & 2.8009 & 0.0342 & +68.5\% & +112.1\% \\
ZUNA 1.1 & 6 & 2.2447 & 2.9176 & 0.0518 & +65.6\% & +105.5\% \\
\bottomrule
\end{tabular*}
\par\vspace{6pt}
\noindent\parbox{\textwidth}{\footnotesize Values are participant means after averaging three study-trained-model seeds or three ZUNA inference seeds. Spherical-spline interpolation is deterministic. Fig.~\ref{fig:training} shows participant-level 95\% confidence intervals; exact intervals and values for each participant and seed are included with the source data.}
\end{table}

\begin{table}[H]
\caption{Trial-Varying Spatial-Mask Distribution}
\label{tab:s7}
\centering
\footnotesize
\setlength{\tabcolsep}{4pt}
\begin{tabular*}{\textwidth}{@{\extracolsep{\fill}}llrrrrr@{}}
\toprule
Dataset & \shortstack{Missing\\channels} & Trials & \shortstack{Fraction\\missing} & \shortstack{Distinct\\subsets} & \shortstack{Channel\\exposure range} & \shortstack{Exposure coefficient\\of variation} \\
\midrule
BCI IV 2a & 3 & 2,592 & 3/22 & 1,259 & 331--394 & 0.0449 \\
BCI IV 2a & 6 & 2,592 & 6/22 & 2,542 & 674--761 & 0.0338 \\
PhysioNet & 8 & 1,341 & 8/64 & 1,341 & 135--217 & 0.0832 \\
PhysioNet & 16 & 1,341 & 16/64 & 1,341 & 306--381 & 0.0440 \\
\bottomrule
\end{tabular*}
\par\vspace{6pt}
\noindent\parbox{\textwidth}{\footnotesize Exposure is the number of evaluated trials in which a channel was absent. The final column reports the population coefficient of variation across channel exposure counts. Full channel-level counts, possible-combination counts, and mask checksums are included in the source data.}
\end{table}

\begin{table}[H]
\caption{OAS Covariance Conditioning in the Cross-Session BCI Analysis: Interquartile Range (IQR)}
\label{tab:s8}
\setlength{\tabcolsep}{2pt}
\centering
\footnotesize
\begin{tabular*}{\textwidth}{@{\extracolsep{\fill}}llrrr@{}}
\toprule
Method & Missing channels & \multicolumn{1}{c}{\shortstack{Median minimum\\eigenvalue [IQR]}} & \multicolumn{1}{c}{\shortstack{Median condition number\\($\times10^3$) [IQR]}} & Full rank \\
\midrule
Target & -- & $1.68\times10^{-4}$ [$1.51\times10^{-4}$, $1.89\times10^{-4}$] & 4.74 [4.12, 5.66] & 100\% \\
Spherical spline & 3 & $1.19\times10^{-4}$ [$1.12\times10^{-4}$, $1.26\times10^{-4}$] & 6.87 [6.21, 7.69] & 100\% \\
Spherical spline & 6 & $1.20\times10^{-4}$ [$1.12\times10^{-4}$, $1.27\times10^{-4}$] & 6.85 [6.17, 7.67] & 100\% \\
DDPM-HDC & 3 & $1.82\times10^{-4}$ [$1.61\times10^{-4}$, $2.06\times10^{-4}$] & 4.41 [3.82, 5.25] & 100\% \\
DDPM-HDC & 6 & $2.06\times10^{-4}$ [$1.80\times10^{-4}$, $2.36\times10^{-4}$] & 3.92 [3.33, 4.67] & 100\% \\
MCFM-HDC & 3 & $1.78\times10^{-4}$ [$1.59\times10^{-4}$, $2.01\times10^{-4}$] & 4.50 [3.91, 5.35] & 100\% \\
MCFM-HDC & 6 & $1.96\times10^{-4}$ [$1.73\times10^{-4}$, $2.23\times10^{-4}$] & 4.11 [3.51, 4.87] & 100\% \\
SAITS & 3 & $1.22\times10^{-4}$ [$1.15\times10^{-4}$, $1.30\times10^{-4}$] & 6.72 [6.05, 7.51] & 100\% \\
SAITS & 6 & $1.20\times10^{-4}$ [$1.13\times10^{-4}$, $1.27\times10^{-4}$] & 6.84 [6.20, 7.66] & 100\% \\
ZUNA 1.1 & 3 & $1.73\times10^{-4}$ [$1.54\times10^{-4}$, $1.93\times10^{-4}$] & 4.71 [4.07, 5.57] & 100\% \\
ZUNA 1.1 & 6 & $1.69\times10^{-4}$ [$1.48\times10^{-4}$, $1.93\times10^{-4}$] & 4.88 [4.14, 5.77] & 100\% \\
\bottomrule
\end{tabular*}
\par\vspace{6pt}
\noindent\parbox{\textwidth}{\footnotesize Every OAS and Ledoit--Wolf covariance had finite condition number and full numerical rank. Ledoit--Wolf restored-covariance median minimum eigenvalues ranged from $1.26\times10^{-4}$ to $2.18\times10^{-4}$ and median condition numbers from $3.73\times10^3$ to $6.47\times10^3$. Complete estimator-specific quartiles and trial-level values are included in the source data.}
\end{table}

\begin{table}[H]
\caption{PhysioNet Learned Minus Spherical Metric Contrasts}
\label{tab:s9}
\centering
\resizebox{\textwidth}{!}{%
\begin{tabular}{lrrrr}
\toprule
Model & Missing-channel MAE ($\mu$V) & OAS Frobenius & OAS Log-Euclidean & OAS AIRM \\
\midrule
DDPM-HDC, 8/16 channels & 7.8044 / 9.5918 & 0.0777 / 0.1400 & 0.2456 / 0.7668 & 0.0257 / 0.3125 \\
MCFM-HDC, 8/16 channels & 8.5956 / 8.0796 & 0.0869 / 0.0987 & 0.3935 / 0.3252 & 0.3799 / $-0.0252$ \\
SAITS, 8/16 channels & $-0.7892$ / $-0.8182$ & 0.0006 / 0.0037 & $-0.3754$ / $-0.5115$ & $-0.3845$ / $-0.4728$ \\
\bottomrule
\end{tabular}
}
\par\vspace{6pt}
\noindent\parbox{\textwidth}{\footnotesize Values are means across participants and seeds. Positive values favor spherical-spline interpolation. Complete participant-by-seed bootstrap 95\% CIs, participant counts by sign, Wilcoxon statistics, BH-adjusted $q$ values, values for each participant and seed, RMSE, and Ledoit--Wolf results are provided with the source data for Table~\ref{tab:s9}.}
\end{table}

\begin{table}[H]
\caption{ZUNA 1.1 Official-Definition Normalized Mean Squared Error (NMSE) Sensitivity in BCI}
\label{tab:s10}
\centering
\begin{tabular}{lrrr}
\toprule
Missing channels & Spherical spline & ZUNA 1.1 & ZUNA minus spherical \\
\midrule
3 & 0.03682 & 0.08309 & 0.04627 \\
6 & 0.04006 & 0.08872 & 0.04867 \\
\bottomrule
\end{tabular}
\par\vspace{6pt}
\noindent\parbox{\textwidth}{\footnotesize NMSE was recomputed on missing channels as mean squared error divided by target mean-square amplitude, matching the normalized error family reported for the pretrained comparator, and then averaged across the three BCI inference seeds and participants. The target denominator was used only for evaluation, not for ZUNA preprocessing or inverse scaling. Corrected ZUNA also had higher signal-reconstruction error under NMSE. Differences in the original corpora and montage protocol define this calculation as an NMSE sensitivity for the present data.}
\end{table}

\begin{table}[H]
\caption{ZUNA 1.1 Metric Contrasts Relative to Spherical-Spline Interpolation}
\label{tab:s11}
\centering
\begin{tabular}{llrrrr}
\toprule
Dataset & Missing channels & MAE ($\mu$V) & OAS Frobenius & OAS Log-Euclidean & OAS AIRM \\
\midrule
BCI IV 2a & 3 & 0.8801 & 0.0181 & 0.0688 & 0.3831 \\
BCI IV 2a & 6 & 0.8890 & 0.0266 & 0.0063 & 0.5049 \\
PhysioNet & 8 & 2.4695 & 0.0394 & $-0.5973$ & 0.0014 \\
PhysioNet & 16 & 2.1122 & 0.0488 & $-1.2409$ & $-0.6729$ \\
\bottomrule
\end{tabular}
\par\vspace{6pt}
\noindent\parbox{\textwidth}{\footnotesize Positive values indicate higher ZUNA error and favor spherical-spline interpolation; negative values favor ZUNA. BCI values are means across nine participants after averaging three inference seeds; their intervals use participant-by-seed resampling. PhysioNet values and intervals use 30 participants and one inference seed. ZUNA-versus-spherical tests were BH corrected across eight endpoints and two missing-channel levels within each dataset (16 tests). Complete CIs, adjusted tests, sign counts, RMSE, seed-specific BCI values, and participant-level PhysioNet values are included in the source data.}
\end{table}

\begin{table}[H]
\caption{Clamp-Free Isotropic Minus Published-Coordinate ZUNA 1.1 Error in BCI}
\label{tab:s12}
\setlength{\tabcolsep}{1.5pt}
\centering
\resizebox{\textwidth}{!}{%
\begin{tabular}{lrrrr}
\toprule
Missing channels & MAE ($\mu$V) [95\% CI] & OAS Frobenius [95\% CI] & OAS Log-Euclidean [95\% CI] & OAS AIRM [95\% CI] \\
\midrule
3 & $-0.0233$ [$-0.0294$, $-0.0171$] & $-0.0010$ [$-0.0016$, $-0.0005$] & $-0.0506$ [$-0.0629$, $-0.0375$] & $-0.0715$ [$-0.0885$, $-0.0542$] \\
6 & $-0.0274$ [$-0.0363$, $-0.0197$] & $-0.0014$ [$-0.0021$, $-0.0008$] & $-0.0650$ [$-0.0900$, $-0.0355$] & $-0.0775$ [$-0.1118$, $-0.0382$] \\
\bottomrule
\end{tabular}
}
\par\vspace{6pt}
\noindent\parbox{\textwidth}{\footnotesize Negative values indicate lower error after isotropically scaling the BCI montage to eliminate coordinate clipping. Entries are participant means and participant-bootstrap 95\% CIs for corrected seed 333. In column order, BH-adjusted $q$ values were 0.0078, 0.0156, 0.0078, and 0.0078 at three channels and 0.0078, 0.0156, 0.0132, and 0.0156 at six channels. The BH family included eight endpoints, two severities, and both isotropic-minus-released and isotropic-minus-spherical contrasts (32 tests). Relative to spherical-spline interpolation, clamp-free MAE remained higher by 0.8593 and 0.8625~$\mu$V; OAS Frobenius differences were 0.0171 (95\% CI 0.0145--0.0198) and 0.0251 (0.0212--0.0295). OAS log-Euclidean CIs spanned zero, while AIRM means and CIs were positive but adjusted $q$ values exceeded 0.05. Complete participant values, Ledoit--Wolf results, coordinate extrema, channel counts, scale factor, software version, and weight checksum are included in the source data.}
\end{table}

\begin{table}[H]
\caption{Participant-Held-Out Method Selection and Classifier Outcomes}
\label{tab:s13}
\centering
\footnotesize
\setlength{\tabcolsep}{3pt}
\begin{tabular*}{\textwidth}{@{\extracolsep{\fill}}lllrrrr@{}}
\toprule
Criterion & \shortstack{Missing\\channels} & Selected method & \shortstack{Prediction-change\\difference} & 95\% interval & \shortstack{Nominal\\adjusted $q$} & \shortstack{Balanced-accuracy\\loss (nominal $q$)} \\
\midrule
MAE & 3 & SAITS & 0.0786 & 0.0303 to 0.1313 & 0.0260 & 0.0382 ($q=0.2578$) \\
MAE & 6 & SAITS & 0.0700 & 0.0266 to 0.1106 & 0.0273 & 0.0109 ($q=0.9102$) \\
Frobenius & 3 & Spherical spline & 0.0876 & 0.0478 to 0.1309 & 0.0156 & 0.0328 ($q=0.2578$) \\
Frobenius & 6 & Spherical spline & 0.0777 & 0.0359 to 0.1258 & 0.0234 & 0.0256 ($q=0.9063$) \\
\bottomrule
\end{tabular*}
\par\vspace{6pt}
\noindent\parbox{\textwidth}{\footnotesize Differences are expressed as proportions relative to prediction-change selection in the other eight participants. Positive values indicate more prediction changes or lower balanced accuracy. Intervals and nominal BH-adjusted $q$ values summarize realized fold contrasts conditionally; fitting and selection uncertainty and fold dependence are not modeled. This qualification applies to Tables~\ref{tab:s13}--\ref{tab:s17}. Multiply differences in proportions by 100 to express them in percentage points. Full outcome intervals and participant values are supplied with the source data.}
\end{table}

\begin{table}[H]
\caption{PhysioNet Participant-Held-Out Method Selection}
\label{tab:s14}
\centering
\footnotesize
\setlength{\tabcolsep}{3pt}
\begin{tabular*}{\textwidth}{@{\extracolsep{\fill}}lllrrrr@{}}
\toprule
Criterion & \shortstack{Missing\\channels} & Selected method & \shortstack{Prediction-change\\difference} & 95\% interval & \shortstack{Nominal\\adjusted $q$} & \shortstack{Balanced-accuracy\\loss (nominal $q$)} \\
\midrule
MAE & 8 & SAITS (30/30) & 0.0744 & 0.0237 to 0.1200 & 0.0129 & 0.0618 ($q=0.0266$) \\
MAE & 16 & SAITS (30/30) & $-0.0694$ & $-0.1213$ to $-0.0206$ & 0.0162 & $-0.0367$ ($q=0.0902$) \\
\addlinespace[1.8pt]
Frobenius & 8 & \rowstack{Spherical spline (17/30);\\SAITS (13/30)} & 0.0833 & 0.0341 to 0.1293 & 0.0119 & 0.0647 ($q=0.0266$) \\
Frobenius & 16 & Spherical spline (30/30) & $-0.0863$ & $-0.1345$ to $-0.0437$ & 0.0119 & $-0.0438$ ($q=0.0350$) \\
\bottomrule
\end{tabular*}
\par\vspace{6pt}
\noindent\parbox{\textwidth}{\footnotesize Entries are differences in proportions relative to prediction-change selection in the other 29 participants. Negative values indicate fewer prediction changes or higher balanced accuracy. Table~\ref{tab:s17} gives correct-prediction-loss differences; all intervals and nominal tests have the conditional scope defined under Table~\ref{tab:s13}.}
\end{table}

\begin{table}[H]
\caption{PhysioNet Sensitivity Restricted to Fully Observed Balanced Accuracy Above 0.5}
\label{tab:s15}
\centering
\footnotesize
\setlength{\tabcolsep}{4pt}
\begin{tabular*}{\textwidth}{@{\extracolsep{\fill}}lcccc@{}}
\toprule
\shortstack{Missing\\channels} & Participants & \shortstack{MAE-selected\\method} & \shortstack{Prediction-change\\difference} & \shortstack{Additional correct-\\prediction loss} \\
\midrule
8 & 24 & SAITS & 6.4 [0.8, 11.8]; $q=0.0989$ & 6.1 [1.9, 10.4]; $q=0.0256$ \\
16 & 24 & SAITS & $-1.4$ [$-5.9$, 2.6]; $q=0.8270$ & $-0.7$ [$-4.6$, 3.0]; $q=0.7931$ \\
\bottomrule
\end{tabular*}
\par\vspace{6pt}
\noindent\parbox{\textwidth}{\footnotesize The 24 above-chance participants selected methods in 23-to-one folds. Prediction-change selection chose DDPM-HDC in all eight-channel folds; at 16 channels, it chose spline in 22 and ZUNA in two. Frobenius selected spline in 13 and SAITS in 11 eight-channel folds, and spline in all 16-channel folds. Entries are percentage-point differences with conditional intervals and tests. Balanced-accuracy losses were 5.8 [0.8, 10.8] ($q=0.0973$) and 0.2 [$-3.7$, 4.2] ($q=0.9861$), respectively.}
\end{table}

\begin{table}[H]
\caption{Method-Selection Sensitivity Excluding ZUNA 1.1}
\label{tab:s16}
\centering
\footnotesize
\setlength{\tabcolsep}{3.5pt}
\begin{tabular*}{\textwidth}{@{\extracolsep{\fill}}lllrrr@{}}
\toprule
Dataset & \shortstack{Missing\\channels} & \shortstack{Prediction-change-\\selected method} & \shortstack{Prediction-change\\difference} & \shortstack{Conditional 95\%\\interval} & \shortstack{Nominal\\BH-adjusted $q$} \\
\midrule
BCI IV 2a & 3 & DDPM-HDC (9/9 folds) & 7.9 & 3.0 to 13.1 & 0.0260 \\
BCI IV 2a & 6 & DDPM-HDC (4/9); MCFM-HDC (5/9) & 7.0 & 2.7 to 11.1 & 0.0273 \\
PhysioNet & 8 & DDPM-HDC (30/30 folds) & 7.4 & 2.4 to 12.0 & 0.0193 \\
PhysioNet & 16 & DDPM-HDC (5/30); spherical spline (25/30) & $-3.3$ & $-8.6$ to 1.7 & 0.4554 \\
\bottomrule
\end{tabular*}
\par\vspace{6pt}
\noindent\parbox{\textwidth}{\footnotesize MAE selected SAITS in every fold after ZUNA exclusion. Entries are MAE-minus-prediction-change-selection percentage-point differences. These no-ZUNA controls were unchanged by the correction. Severe PhysioNet retained a negative mean with an interval spanning zero; nominal $q=0.4554$.}
\end{table}

\begin{table}[H]
\caption{Prediction-Transition Decomposition Under MAE-Based Method Selection}
\label{tab:s17}
\centering
\footnotesize
\setlength{\tabcolsep}{4pt}
\begin{tabular*}{\textwidth}{@{\extracolsep{\fill}}llrrrr@{}}
\toprule
Dataset & \shortstack{Missing\\channels} & \shortstack{Additional\\correct-to-wrong} & 95\% CI & \shortstack{Additional\\wrong-to-correct} & 95\% CI \\
\midrule
BCI IV 2a & 3 & 5.5 ($q=0.0391$) & 2.4 to 9.0 & 1.7 ($q=0.0625$) & 0.5 to 3.0 \\
BCI IV 2a & 6 & 3.8 ($q=0.0990$) & 0.7 to 7.0 & 2.7 ($q=0.0469$) & 1.3 to 4.1 \\
PhysioNet & 8 & 6.7 ($q=0.0043$) & 3.0 to 10.4 & 0.7 ($q=0.5969$) & $-2.1$ to 3.4 \\
PhysioNet & 16 & $-5.6$ ($q=0.0126$) & $-9.4$ to $-1.7$ & $-1.4$ ($q=0.5299$) & $-4.0$ to 1.3 \\
\bottomrule
\end{tabular*}
\par\vspace{6pt}
\noindent\parbox{\textwidth}{\footnotesize Rates use all evaluation trials as the denominator. Values are MAE-minus-prediction-change-selection percentage-point differences: positive correct-to-wrong values add errors, whereas positive wrong-to-correct values add corrections. The latter decomposition is exploratory. Intervals and nominal tests retain the conditional scope under Table~\ref{tab:s13}.}
\end{table}

\begin{table}[H]
\caption{Exploratory Prediction-Change Selection Margins and Held-Out Ranks}
\label{tab:s18}
\centering
\footnotesize
\begin{tabular*}{\textwidth}{@{\extracolsep{\fill}}llrrrrrrr@{}}
\toprule
Dataset & \shortstack{Missing\\channels} & \shortstack{Median gap\\(pp)} &
\multicolumn{5}{c}{Held-out rank counts (1 is lowest error)} & \shortstack{Selected-policy\\mean rate (\%)} \\
\cmidrule(lr){4-8}
 & & & 1 & 2 & 3 & 4 & 5 & \\
\midrule
BCI IV 2a & 3 & 4.398 & 7 & 2 & 0 & 0 & 0 & 30.2 \\
BCI IV 2a & 6 & 0.362 & 1 & 6 & 2 & 0 & 0 & 47.4 \\
PhysioNet & 8 & 5.613 & 18 & 6 & 1 & 5 & 0 & 16.4 \\
PhysioNet & 16 & 0.345 & 3 & 2 & 5 & 11 & 9 & 36.6 \\
\bottomrule
\end{tabular*}
\par\vspace{6pt}
\noindent\parbox{\textwidth}{\footnotesize Gap is the difference between the two lowest selection-cohort mean prediction-change rates. Rank counts use shared minimum ranks after rounding rates to 12 decimals. In severe PhysioNet, 20 participants have a minimum rank of 4 or 5, and four additional participants have a selected-method tie spanning ranks 3--4. Selected-policy means average each fold's selected method in its excluded participant, not a single pooled winner.}
\end{table}

\FloatBarrier
\section{Software and Reproduction}
\label{app:software}

Analyses used Python, NumPy, pandas, SciPy, scikit-learn, pyRiemann, MNE-Python, and PyTorch; figures used Matplotlib, seaborn, and SciencePlots. Reproducibility code, software specifications, corrected source tables, the observed-only ZUNA adaptation, and exploratory diagnostic code are available at \url{https://github.com/jiwoonl/eeg-reconstruction-benchmark}. Raw EEG remains available from the public dataset repositories. AI assistance is disclosed in the Acknowledgment.

\end{document}